\documentclass[journal=jctcce,manuscript=article]{achemso}
\usepackage{graphicx}
\usepackage{amsmath}
\usepackage{booktabs}
\usepackage{multirow}
\usepackage{bm}
\usepackage[hidelinks]{hyperref}
\usepackage{tabularx}
\usepackage{caption}
\author{Qiang Zhang}
\affiliation{The State Key Laboratory of Physical Chemistry of Solid Surfaces, Fujian Provincial Key Laboratory of Theoretical and Computational Chemistry, and College of Chemistry and Chemical Engineering, Xiamen University, Xiamen, Fujian 361005, China}
\author{Weihao Jiang}
\affiliation{The State Key Laboratory of Physical Chemistry of Solid Surfaces, Fujian Provincial Key Laboratory of Theoretical and Computational Chemistry, and College of Chemistry and Chemical Engineering, Xiamen University, Xiamen, Fujian 361005, China}
\author{Jian Jiang}
\affiliation{The State Key Laboratory of Physical Chemistry of Solid Surfaces, Fujian Provincial Key Laboratory of Theoretical and Computational Chemistry, and College of Chemistry and Chemical Engineering, Xiamen University, Xiamen, Fujian 361005, China}
\author{Wei Wu}
\affiliation{The State Key Laboratory of Physical Chemistry of Solid Surfaces, Fujian Provincial Key Laboratory of Theoretical and Computational Chemistry, and College of Chemistry and Chemical Engineering, Xiamen University, Xiamen, Fujian 361005, China}
\author{Peifeng Su}
\email{supi@xmu.edu.cn}
\affiliation{The State Key Laboratory of Physical Chemistry of Solid Surfaces, Fujian Provincial Key Laboratory of Theoretical and Computational Chemistry, and College of Chemistry and Chemical Engineering, Xiamen University, Xiamen, Fujian 361005, China}

\title{Topologically Decoupled Equivariant Learning of Component-Resolved Non-Covalent Interaction Energies}

\abbreviations{
DM-EDA, density matrix-based energy decomposition analysis;
  ML, machine learning;
  MACE, Message Passing Atomic Cluster Expansion;
  SCF, self-consistent field;
  TOD-MACE, Topologically Decoupled MACE;
  BAEB, B{\"o}hm--Ahlrichs exponential basis;
  CMM, Completely Multipolar Model
}

\SectionNumbersOn
\begin{document}







\begin{abstract}
Accurately resolving the individual physical components of non-covalent interactions is essential for the mechanistic understanding of molecular recognition and biomolecular assembly, and for the rational design of materials. These components span orders of magnitude in energy and can only be obtained by energy decomposition analysis relative to a chosen fragmentation of the system, so their direct evaluation by \textit{ab initio} methods becomes prohibitive for large or conformationally flexible complexes. Here, we introduce the Topologically Decoupled Message Passing Atomic Cluster Expansion (TOD-MACE), a component-resolved equivariant neural network that separates intramolecular environment encoding from intermolecular message passing and predicts the individual components as well as their sum. On a DES370K test subset labeled by density-matrix energy decomposition analysis (DM-EDA), TOD-MACE reaches mean absolute errors of 0.015-0.037~$\mathrm{kcal\,mol^{-1}}$ for interaction components and 0.050~$\mathrm{kcal\,mol^{-1}}$ for the total interaction energy. On the Splinter protein--ligand benchmark labeled by SAPT0, the same architecture reaches a total interaction MAE of 0.120~$\mathrm{kcal\,mol^{-1}}$, compared with 0.219~$\mathrm{kcal\,mol^{-1}}$ for AP-Net retrained on the same split. These results indicate that topological decoupling offers an accurate and transferable route to component-resolved modeling of non-covalent interactions.
\end{abstract}
\section{Introduction}

Quantitative resolution of non-covalent interactions (NCIs) is fundamental to elucidating drug binding, biomolecular folding, and molecular recognition, wherein the quantity of interest is the intermolecular interaction energy ($\Delta E^{\mathrm{int}}$) rather than the total energy ($E_{\mathrm{total}}$)~\cite{NI1977,NI2000,NI2016,assembly2016,HB,NI2022-2,NI2022,book2013,Wang2025ProteinReview,SAPT0,SAPT0_1,SAPT0_2}. However, accurately and efficiently modeling NCIs remains challenging across existing computational frameworks. \textit{Ab initio} electronic structure methods face prohibitive computational scaling for large systems; although machine learning interatomic potentials (MLIPs)~\cite{sm2019,zeng2020,Ko2021,fra2024,AIMNET2,Oli2024,Unke2021MLFF} overcome this bottleneck, they typically either predict total energies or treat $\Delta E^{\mathrm{int}}$ as an undifferentiated scalar. Meanwhile, energy decomposition analysis (EDA)~\cite{Kitaura1976EDA,Khaliullin2007ALMO,Horn2016ALMO,Su2009EDA,SAPT0,SAPT0_2} offers physical interpretability, yet both its \textit{ab initio} evaluation and current machine learning models face substantial computational or representational limitations.

General MLIPs clearly illustrate this trade-off. Architectures have progressed rapidly from local descriptor models such as BPNN~\cite{bpnn2007} and DeepPot-SE~\cite{Zhang2018DeepPot}, through invariant message passing neural networks such as SchNet~\cite{Schutt2018SchNet} and PhysNet~\cite{Unke2019PhysNet}, to E(3)-equivariant networks including NequIP~\cite{Batzner2022NequIP}, MACE~\cite{mace2022}, and Allegro~\cite{Musaelian2023Allegro}. Although they have been extended to non-covalent complexes via pretrained potentials such as ANI-1x~\cite{Smith2018ANI1x} and MACE-OFF~\cite{maceoff}, these models remain confined to predicting $E_{\mathrm{total}}$. Evaluating $\Delta E^{\mathrm{int}}$ therefore relies on supramolecular subtraction, which is prone to error accumulation and demands unrealistic error cancellation between separate monomer and dimer calculations because $\Delta E^{\mathrm{int}}$ is orders of magnitude smaller than $E_{\mathrm{total}}$~\cite{metcalf2020approaches,glick2020apnet,Na_2026}.

To avoid the error accumulation inherent in the supramolecular approach, a second class of methods directly predicts $\Delta E^{\mathrm{int}}$ or applies physics-based corrections to it~\cite{Illarionov2023HybridFFNN,Kabylda2025SO3LR,Chen2026PhyNEO}. These methods either augment baselines with physics-inspired long-range terms, such as machine-learned XDM dispersion (MLXDM)~\cite{tu2024mlxdm} and \textit{ab initio} dispersion potentials (DispML)~\cite{villot2024dispml,lao2024improving}, or use data-driven quantum-AI frameworks to fit specific contacts ranging from halogen--$\pi$ interactions~\cite{engelhardt2025qmai} to polymer force fields~\cite{chen2023intermolecular}. Nevertheless, these approaches still treat $\Delta E^{\mathrm{int}}$ as a single scalar or append an empirical dispersion tail. Without resolving the underlying physical components, they offer limited mechanistic insight and make transferability across chemically diverse environments harder to assess.

Another line of work recovers this physical resolution by building on EDA, which partitions $\Delta E^{\mathrm{int}}$ into physically meaningful components (e.g., electrostatics, Pauli repulsion, and polarization) rather than an undifferentiated scalar~\cite{Kitaura1976EDA,Khaliullin2007ALMO,Horn2016ALMO,Su2009EDA,SAPT0,SAPT0_2}. Several machine learning approaches have been developed to bypass the computational cost of \textit{ab initio} EDA while preserving this component structure, spanning early multipole and SAPT models such as CLIFF~\cite{schriber2021cliff} and CONI-Net~\cite{konrad2021coninet}, AP-Net for protein--ligand complexes~\cite{glick2020apnet,glick2024apnet}, and charge-transfer models for aqueous systems~\cite{tahmasbi2025scalable}. Despite this progress, key representational limitations remain. Because $\Delta E^{\mathrm{int}}$ is defined with respect to monomer partitioning, models must encode monomer membership to distinguish intramolecular from intermolecular interactions, yet many rely on atom-centered descriptors that lack this assignment~\cite{metcalf2020approaches}. Furthermore, approximating fragment interactions via fixed pairwise atomic summations~\cite{glick2024apnet} would restrict their ability to capture how the local environments of both monomers modulate individual components~\cite{Low2023ThreeBody}. Equivariant message-passing potentials, in particular the Message Passing Atomic Cluster Expansion (MACE)~\cite{mace2022,Batatia2022Design,Kovacs}, possess the many-body representational capacity needed to describe these complex local environments; however, their standard formulation learns only a single total-energy target and lacks explicit monomer assignment.

In this work, we propose an equivariant graph neural network designed to address the pairwise-additivity limitations of existing component-based models and the inadequate representation of local monomer environments and intermolecular radial physics in canonical equivariant networks. We term this model TOD-MACE (Topologically Decoupled Message Passing Atomic Cluster Expansion), an architectural variant of the MACE framework.

Instead of the conventional atomic-pairwise summation, we introduce a topologically decoupled energy partitioning scheme that resolves each EDA component at the atomic level into an intra-monomer environmental correction and an effective intermolecular interaction. To complement this topological separation within the interaction layers, we incorporate a physics-aware multi-channel exponential radial basis in place of the standard Bessel basis~\cite{bohm1982study,beylkin2010exponential}. Together, these architectural innovations enable TOD-MACE to capture complex many-body monomer environments and short-range intermolecular physics, which we systematically validate across diverse neutral and charged dimer benchmarks as well as out-of-distribution potential energy curve scans.

\section{Methodology and Computational Details}
\label{subsec:mace_background}

\subsection{Topologically Decoupled Energy Partitioning}
\label{subsec:tod_mace}
MACE is an equivariant neural network architecture that iteratively updates atomic representations through message passing coupled with tensor product expansions~\cite{mace2022,Batatia2022Design}. TOD-MACE retains this computational core, including equivariant tensor product expansions and message passing, while re-engineering four key components, namely energy partitioning, message passing topology, radial basis functions, and readout, to align with the physics of weak intermolecular interactions.

In the development of machine learning potentials, the choice of energy partitioning profoundly impacts the model's physical fidelity and transferability. To resolve complex intermolecular interactions with rigorous physical interpretability independent of intermediate wavefunctions, in this work, we employ DM-EDA,\cite{DM-EDA} a density-matrix reformulation of GKS-EDA\cite{GKS-EDA,GKS-EDA_overview,inbook} that expresses each energy-decomposition term directly through the fragment density matrices rather than through intermediate-state Kohn--Sham orbitals. When evaluated with Kohn--Sham DFT densities, DM-EDA recovers GKS-EDA as a special case. Within this single-reference variational supermolecular framework, the total intermolecular interaction energy ($\Delta E^{\mathrm{int}}$) is rigorously partitioned into four physically meaningful terms:
\begin{equation}
\Delta E^{\mathrm{int}} = \Delta E^{\mathrm{ele}} + \Delta E^{\mathrm{exrep}} + \Delta E^{\mathrm{pol}} + \Delta E^{\mathrm{corr}} 
\end{equation}
which correspond to electrostatics ($\Delta E^{\mathrm{ele}}$), Pauli repulsion ($\Delta E^{\mathrm{exrep}}$), polarization ($\Delta E^{\mathrm{pol}}$), and electron correlation effects ($\Delta E^{\mathrm{corr}}$), respectively.

To model EDA components within a machine-learned framework, recent approaches have commonly adopted an atom-pairwise decomposition, treating the interaction energy as a sum of atom-pair contacts, $\Delta E^{\mathrm{int}}=\sum_{i\in A}\sum_{j\in B} \Delta E_{ij}$, where $A$ and $B$ are the two fragments and $\Delta E_{ij}$ is the pairwise contribution of atoms $i$ and $j$~\cite{glick2024apnet}. However, several DM-EDA terms, such as polarization and Pauli repulsion, are intrinsically non-pairwise additive, so traditional pairwise models, which force these many-body contributions into a sum of atom pairs, cannot in principle resolve dynamic electronic screening and charge delocalization~\cite{glick2020apnet,glick2024apnet,Low2023ThreeBody}. For the same reason, the effective interaction acting on atom $i$ is modulated by the electronic response and density deformation of its host monomer and cannot be reconstructed from isolated intermonomer contacts alone.

To reflect this physical reality and resolve the four DM-EDA terms, TOD-MACE introduces a topologically decoupled framework at the inception of its network design. Throughout, a term denotes a quantity of the DM-EDA decomposition and a component denotes the corresponding model output; each term is predicted by a dedicated output component of the network. For a general system of $N_{\mathrm{mono}}$ monomers ($N_{\mathrm{mono}}=2$ throughout this work), each term is expanded into two atomic contributions per atom: an intra-monomer environmental correction $\widetilde{\Delta E}_{i}^{\mathrm{env},K}$ and an effective intermolecular energy $\widetilde{\Delta E}_{i}^{\mathrm{eff\text{-}inter},K}$. Here, $K$ denotes electrostatics ($\mathrm{ele}$), exchange-repulsion ($\mathrm{exrep}$), polarization ($\mathrm{pol}$), or electron correlation ($\mathrm{corr}$), and $i$ denotes an atom in $\mathcal{A}_M$, the atom set of monomer $M$. The former captures the stabilization or penalty associated with the local deformation and electron-cloud polarization of the host monomer upon complexation, while the latter represents the environment-modulated non-covalent interaction between different monomers. The model output for term $K$ is obtained by summing these contributions over all atoms of all monomers:
\begin{equation}
\widetilde{\Delta E}^{K}
=
\sum_{M=1}^{N_{\mathrm{mono}}}
\sum_{i \in \mathcal{A}_M}
\left(
\widetilde{\Delta E}_{i}^{\mathrm{env},K}
+
\widetilde{\Delta E}_{i}^{\mathrm{eff\text{-}inter},K}
\right)
\label{eq:topological_partition}
\end{equation}

This formulation directly mirrors the architectural separation of intra- and inter-monomer representations within the network. Because the intermolecular message passing (Layer-2) builds upon the node representations already updated by the intramolecular covalent environment (Layer-1),  $\widetilde{\Delta E}_{i}^{\mathrm{eff\text{-}inter},K}$ transcends a purely isolated contact. It represents the actual non-covalent interaction dynamically screened and modulated by the specific topological and electronic context of the host monomer. The notations used throughout this work are summarized in Table~\ref{tab:notation}.

\begin{table*}[!t]
\centering
\caption{Notations in this work}
\label{tab:notation}
\footnotesize
\renewcommand{\arraystretch}{1.0}

\begin{tabularx}{1.0\textwidth}{@{}lX@{}}
\toprule
Symbol & Description \\
\midrule

\multicolumn{2}{@{}l}{\textit{Reference quantities from DM-EDA}} \\[0.3ex]
$\Delta E^{\mathrm{int}}$
& Total intermolecular interaction energy \\
$\Delta E^{K}$
& Reference value of term $K$, with
  $K=\mathrm{ele}$, $\mathrm{exrep}$, $\mathrm{pol}$, or $\mathrm{corr}$ \\
$\Delta E^{K,\mathrm{res}}$
& Reference residual for the electrostatic or correlation term after subtracting its analytic baseline \\

\midrule
\multicolumn{2}{@{}l}{\textit{Model quantities}} \\[0.3ex]
$\widetilde{\Delta E}^{K}$
& Predicted value of component $K$ \\
$\widetilde{\Delta E}^{\mathrm{int}}$
& Predicted total, obtained as the sum of the four predicted components \\
$\widetilde{\Delta E}^{K,\mathrm{res}}$
& Network output for electrostatics or correlation, that is, the predicted residual \\
$\widetilde{\Delta E}^{\mathrm{env},K}_{i}$
& Predicted intramolecular environmental correction assigned to atom $i$ \\
$\widetilde{\Delta E}^{\mathrm{eff\text{-}inter},K}_{i}$
& Predicted effective intermolecular contribution assigned to atom $i$ \\
$\Delta E_{\mathrm{MTP}}$
& Multipolar electrostatic baseline evaluated with the predicted MBIS moments of the monomers \\
$\Delta E_{\mathrm{D3(BJ)}}^{\mathrm{disp}}$
& D3(BJ) dispersion energy of the same dimer \\
$\widetilde{q}_{i}$, $\widetilde{\bm{\mu}}_{i}$,
$\widetilde{\Theta}_{i,\alpha\beta}$
& Predicted MBIS charge, dipole, and traceless quadrupole of atom $i$ \\

\bottomrule
\end{tabularx}

\vspace{2pt}
\noindent
\begin{minipage}{1.0\textwidth}
\footnotesize
A tilde denotes a predicted quantity, and the same symbol without a tilde denotes the corresponding reference value.
\end{minipage}
\end{table*}

\begin{figure}[!t]
    \centering
    \includegraphics[width=1.00\linewidth]{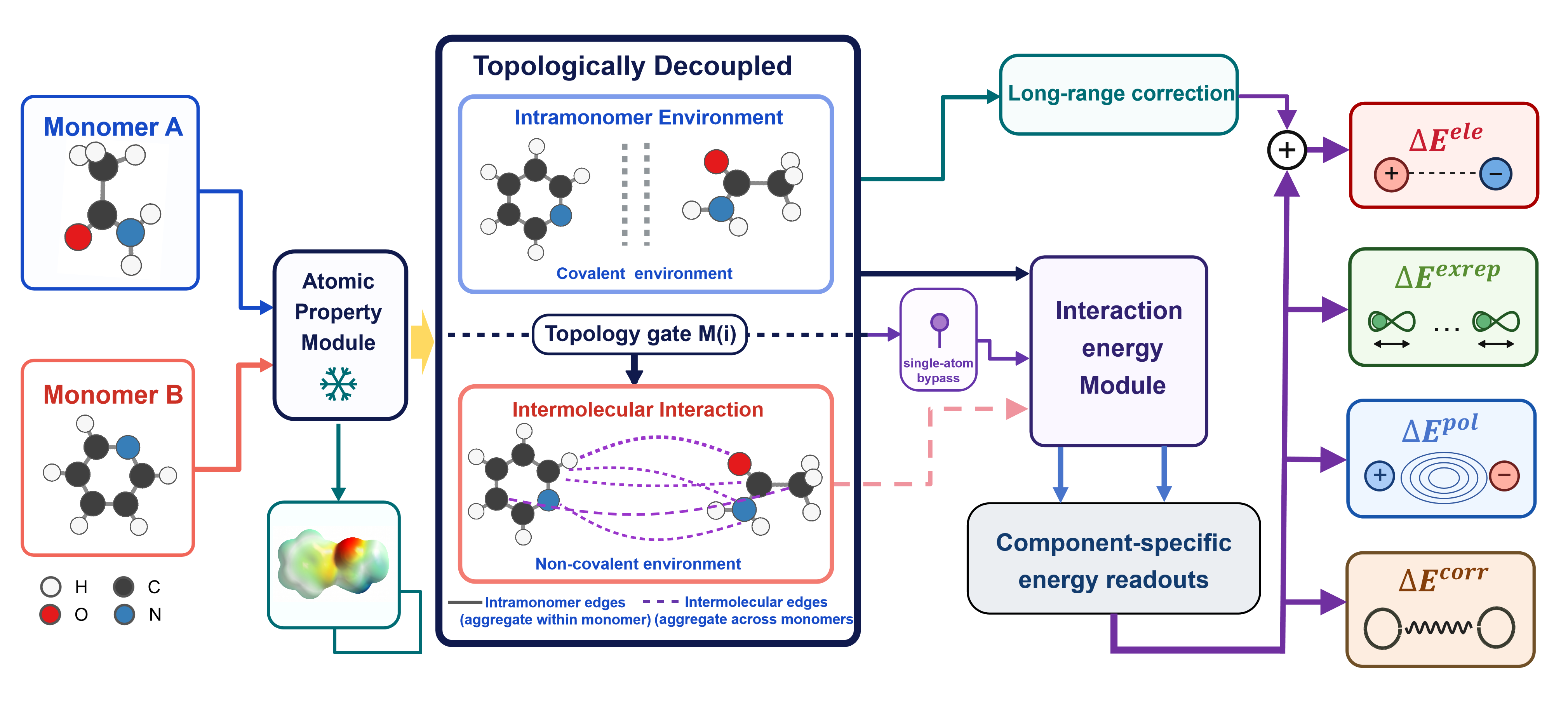}
    \caption{Overview of the TOD-MACE framework for component-resolved interaction-energy prediction.}
    \label{fig:mace_tod_mace_framework}
\end{figure}

Figure~\ref{fig:mace_tod_mace_framework} connects the DM-EDA energy partition to the corresponding prediction architecture. The framework contains an auxiliary MACE-based atomic-property module and the TOD-MACE interaction-energy module developed in this work. The two modules are trained separately and perform distinct functions in the prediction workflow.

In the auxiliary pathway, isolated monomer geometries are processed independently by a separately trained and frozen MACE-based atomic-property model. The model predicts minimal basis iterative stockholder (MBIS) atomic charges, dipoles, and traceless quadrupoles.\cite{MBIS} These predicted atomic multipoles are used by the multipolar force field to provide the long-range electrostatic baseline. The predicted atomic charge $\widetilde q_i$ is also transferred to TOD-MACE as an auxiliary node feature.

The central module represents TOD-MACE, which predicts the component-resolved intermolecular interaction energies. Message passing follows the molecular topology. Layer-1 updates each atom using neighbors within the same monomer, encoding its local intramolecular environment. Layer-2 then exchanges messages across monomers using these environment-resolved features. The readout is dual-channel and component-specific: for each of the four components, a linear map on the Layer-1 scalar feature yields the per-atom intramolecular correction $\widetilde{\Delta E}_{i}^{\mathrm{env},K}$, and a component-specific MLP on the Layer-2 scalar feature yields the per-atom effective intermolecular contribution $\widetilde{\Delta E}_{i}^{\mathrm{eff\text{-}inter},K}$.

\subsection{Topologically Decoupled Message Passing}

\subsubsection{Topological Message Passing Protocol}

The energy partitioning defined in Section 2.1 sets the target quantities of TOD-MACE. The message-passing framework used to compute these quantities from atomic coordinates is described below.

To consider intermolecular interactions in the context of each monomer's local environment, we explicitly define the molecular topology. The global atomic set $\mathcal{A}$ is partitioned into $N_{\mathrm{mono}}$ disjoint monomer subsets $\mathcal{A}_M$:
\begin{equation}
\mathcal{A} = \bigcup_{M=1}^{N_{\mathrm{mono}}} \mathcal{A}_M, \quad \text{s.t.} \quad \mathcal{A}_M \cap \mathcal{A}_{M'} = \emptyset \quad (\forall M \neq M')
\end{equation}
where $\mathcal{A}$ is the atom set of the full complex, and $\mathcal{A}_M$ and $\mathcal{A}_{M'}$ are the atom subsets for monomers $M$ and $M'$. The indices $M$ and $M'$ label monomers. The mapping $\mathcal{M}$ assigns each atom $i$ to its monomer index, so $\mathcal{M}(i)\in\{1,\ldots,N_{\mathrm{mono}}\}$. Layer-1 pools features only from atoms in the same monomer, for which $\mathcal{M}(j)=\mathcal{M}(i)$, whereas Layer-2 passes messages between different monomers, for which $\mathcal{M}(j)\neq\mathcal{M}(i)$.

For each message-passing layer $t$, the one-particle basis of atom $i$, $A_i^{(t)}$, is constructed by pooling over its local neighbors. Its components $A_{i,\widetilde{k}l_\xi m_\xi}^{(t)}$ are labeled by the input channel $\widetilde{k}$, the angular-momentum degree $l_\xi$, and the magnetic projection $m_\xi$. The higher-order equivariant features are constructed as $B_{i,\eta_\nu kLM}^{(t)}$:
\begin{equation}
B_{i,\eta_\nu kLM}^{(t)}
=
\sum_{l_1,m_1,\ldots,l_\nu,m_\nu}
C_{\eta_\nu,(l_1m_1,\ldots,l_\nu m_\nu)}^{LM}
\prod_{\xi=1}^{\nu}
\left(
\sum_{\widetilde{k}}
w_{k\widetilde{k}l_\xi}^{(t)}
A_{i,\widetilde{k}l_\xi m_\xi}^{(t)}
\right).
\label{eq:tensor_product}
\end{equation}
where \(\nu\) specifies the tensor-product order, and
\(\xi\in\{1,\ldots,\nu\}\) indexes those factors. The generalized Clebsch--Gordan coefficient \(C_{\eta_\nu,(l_1m_1,\ldots,l_\nu m_\nu)}^{LM}\) couples them to output angular-momentum degree \(L\) and magnetic projection \(M\); \(\eta_\nu\) labels the coupling path. The channels \(\widetilde{k}\) and \(k\) are the input and output channels, respectively, and \(w_{k\widetilde{k}l_\xi}^{(t)}\) is the layer-dependent weight that mixes input channels for factor \(\xi\). TOD-MACE uses a maximum correlation order of $\nu=3$, corresponding to a four-atom message. This value is inherited from the MACE architecture and was not re-optimized for the present task.\cite{mace2022,maceoff}

The components $B_{i,\eta_\nu kLM}^{(t)}$ are linearly combined to form the message $m_i^{(t)}$, whose components are $m_{i,kLM}^{(t)}$. The atomic state is \(\sigma_i^{(t)}=(\bm{r}_i,z_i,h_i^{(t)})\), where \(\bm{r}_i\) is the position vector, \(z_i\) is the chemical-species label, and \(h_i^{(t)}\) is the node-feature set:
\begin{subequations}
\label{eq:residual_update}
\begin{align}
m_{i,kLM}^{(t)}
&=
\sum_{\nu}
\sum_{\eta_\nu}
W_{z_i kL,\eta_\nu}^{(t)}
B_{i,\eta_\nu kLM}^{(t)},
\label{eq:residual_update_a}\\
h_{i,kLM}^{(t+1)}
&=
U_t^{kL}\!\left(\sigma_i^{(t)},m_i^{(t)}\right)
=
\sum_{\widetilde{k}}
W_{kL,\widetilde{k}}^{(t)}
m_{i,\widetilde{k}LM}^{(t)}
+
\sum_{\widetilde{k}}
W_{z_i kL,\widetilde{k}}^{(t)}
h_{i,\widetilde{k}LM}^{(t)} .
\label{eq:residual_update_b}
\end{align}
\end{subequations}
where \(h_{i,kLM}^{(t)}\) is the node-feature coefficient indexed by channel
\(k\), angular-momentum degree \(L\), and magnetic projection \(M\).
The element-dependent weights \(W_{z_i kL,\eta_\nu}^{(t)}\) combine the
higher-order features into the message, and \(U_t^{kL}\) is the linear TOD-MACE
update for layer \(t\), channel \(k\), and degree \(L\). The weights
\(W_{kL,\widetilde{k}}^{(t)}\) mix message channels, whereas
\(W_{z_i kL,\widetilde{k}}^{(t)}\) mix residual node-feature coefficients
and depend on the receiving atom's species \(z_i\). Both topologically
decoupled layers use this update, followed by the boundary treatments
described below.

\subsubsection{Layer-1: Local Intramolecular Environment}
\label{subsec:layer1_intramolecular}

To capture the intramolecular environment of each monomer, Layer-1 restricts message passing to spatial neighbors within that monomer. The resulting atomic features encode the local chemical environment within its covalent framework.

Atomic multipoles are generated using a pretrained and frozen MACE atomic-property model~\cite{mace2022}. The model is applied independently to each isolated monomer, and its predictions remain fixed throughout TOD-MACE training. The predicted dipoles and quadrupoles contribute only to the analytical multipolar electrostatic baseline. Details of the atomic-property model and multipolar baseline are provided in Sections S1 and S2 of the Supporting Information.

The atomic charge is introduced into the TOD-MACE model as an explicit intramonomer descriptor. Specifically, for atom \(i\), the predicted MBIS charge \(\widetilde q_i\) is concatenated with the elemental one-hot attribute and projected into the invariant scalar
feature space:
\begin{equation}
h_i^{(0)}
=
\bm{W}_{\mathrm{embed}}
\left[
\bm{v}_{\mathrm{elem}}^{Z_i},\,
\tilde{q}_i
\right].
\label{eq:predicted_charge_embedding}
\end{equation}
where $\bm{v}_{\mathrm{elem}}^{Z_i}$ denotes the one-hot encoding of atomic number $Z_i$, $\tilde{q}_i$ is the predicted atomic partial charge, and the bracketed vector represents their concatenation. The learnable map $\bm{W}_{\mathrm{embed}}$ projects these concatenated attributes into copies of the $0\mathrm{e}$ irreducible representation, yielding the initial node feature $h_i^{(0)}$. Because this embedding is a scalar representation, its angular indices satisfy $l=m=0$, and $h_{i,\widetilde{k}00}^{(0)}$ is abbreviated as $h_{i,\widetilde{k}}^{(0)}$, where $\widetilde{k}$ indexes the embedding channels.

In Layer-1, the scalar features of each neighboring atom \(j\),
\(h_{j,\widetilde{k}}^{(0)}\), are first mixed by \(W_{k\widetilde{k}}^{(1)}\) and subsequently coupled to the radial and angular edge features. This aggregation is restricted to atom pairs within the same monomer ($\mathcal{M}(j)=\mathcal{M}(i)$). Under the combined scalar-input and intramonomer-edge constraints, the general equivariant convolution simplifies to:
\begin{equation}
\begin{aligned}
A_{i,kl_1m_1}^{(1)}
&=
\sum_{\substack{
j\in\mathcal N(i)\\
\mathcal{M}(j)=\mathcal{M}(i)\\
r_{ij}\leq r_{\max}^{\mathrm{intra}}
}}
R_{kl_1}^{\mathrm{Bessel}}(r_{ij})
Y_{l_1m_1}
\left(
\bm{u}_{ij}
\right)
\sum_{\widetilde{k}}
W_{k\widetilde{k}}^{(1)}
h_{j,\widetilde{k}}^{(0)} .
\end{aligned}
\label{eq:layer1_convolution}
\end{equation}
where $i$ and $j$ index the central atom and a neighboring atom. The position vector of atom $i$ is $\bm{r}_i$, $r_{ij}=\|\bm{r}_j-\bm{r}_i\|$ is the interatomic distance, and \(\bm{u}_{ij}=(\bm{r}_j-\bm{r}_i)/r_{ij}\) is the unit vector from $i$ to $j$. The set $\mathcal N(i)$ contains spatial neighbors of $i$; this sum retains only neighbors in the same monomer with $r_{ij}\leq r_{\max}^{\mathrm{intra}}$, the intramolecular cutoff. The output $A_{i,kl_1m_1}^{(1)}$ is the Layer-1 basis component at channel $k$, angular-momentum degree $l_1$, and magnetic projection $m_1$. These indices specify the spherical harmonic \(Y_{l_1m_1}(\bm{u}_{ij})\), while $k$ and $\widetilde{k}$ label output and input feature channels, respectively. The radial coefficient $R_{kl_1}^{\mathrm{Bessel}}(r_{ij})$ is generated by a radial MLP from cutoff-weighted Bessel features. The weights $W_{k\widetilde{k}}^{(1)}$ mix input scalar channels into output channels.

Intramolecular features \(B_i^{(1)}\) are obtained by substituting \(A_i^{(1)}\) into the general symmetrized tensor-product construction defined in Eq.~\ref{eq:tensor_product}. Consequently, Layer-1 encodes each monomer's local intramolecular environment and charge distribution without introducing intermolecular information.

A special topological boundary condition arises for single-atom monomers, such as \(\mathrm{Na}^{+}\) and \(\mathrm{Cl}^{-}\). For an atom \(i\) in such a monomer, the intramolecular neighborhood is empty, so Eq.~\ref{eq:layer1_convolution} produces no neighbor contribution. \(h_i^{(1)}\) denotes the atom latent equivariant feature representation at the output of Layer-1, which is passed to Layer-2. For a single-atom monomer, the bypass maps the initial scalar feature into the compatible \(0e\) channels of this representation; higher-order channels are zero in this branch:
\begin{equation}
h_i^{(1)}
=
\begin{cases}
\mathcal{F}_{\mathrm{update}}^{(1)}
\left(
h_i^{(0)}, B_i^{(1)}
\right),
&
N_{\mathcal{M}(i)} > 1,
\\[1.5ex]
\bm{W}_{\mathrm{bypass}} h_i^{(0)},
&
N_{\mathcal{M}(i)} = 1,
\end{cases}
\label{eq:bypass}
\end{equation}

\noindent where \(N_{\mathcal{M}(i)} = |\mathcal{A}_{\mathcal{M}(i)}|\) is the number of atoms in the monomer containing atom \(i\). \(\mathcal{F}_{\mathrm{update}}^{(1)}\) denotes the standard Layer-1 interaction and the equivariant update of the product base. For single-atom monomers, the \(\mathrm{O}(3)\)-equivariant linear map \(\bm{W}_{\mathrm{bypass}}\) transfers the elemental and charge information encoded in \(h_i^{(0)}\) into compatible Layer-1 output channels.

\subsubsection{Layer-2: Intermolecular Message Passing Based on Environment-Resolved Representations}
\label{subsec:layer2_intermolecular}

Graph messages are constructed exclusively between atoms from different monomers ($\mathcal{M}(j)\neq\mathcal{M}(i)$), enabling dedicated modeling of non-covalent interactions. Layer-2 replaces the Bessel basis with an exponential basis built on the B{\"o}hm--Ahlrichs description of short-range repulsion (BAEB)~\cite{bohm1982study}. Each radial channel decays as $\exp(-\beta_n\eta_{ij}r_{ij})$, so the channels differ in decay rate rather than in oscillation period, and all of them are multiplied by the same smooth cutoff envelope. This basis supplies the radial inputs to the convolution below. Starting from the intramolecular representations $h_j^{(1)}$ produced by Layer-1, the shared Layer-2 one-particle basis is constructed as follows:
\begin{equation}
\begin{aligned}
A_{i,kl_3m_3}^{(2)}
&=
\sum_{\substack{
j\in\mathcal{N}(i)\\
\mathcal{M}(j)\neq\mathcal{M}(i)\\
r_{ij}\leq r_{\max}^{\mathrm{inter}}
}}
\sum_{\substack{l_1,m_1\\l_2,m_2}}
C_{l_1m_1,l_2m_2}^{l_3m_3}
R_{kl_1l_2l_3}^{\mathrm{BAEB}}(r_{ij})
Y_{l_1m_1}\left(\bm{u}_{ij}\right)
\sum_{\widetilde{k}}
W_{k\widetilde{k}l_2}^{(2)}
h_{j,\widetilde{k}l_2m_2}^{(1)}.
\end{aligned}
\label{eq:layer2_convolution}
\end{equation}
\noindent where $A_{i,kl_3m_3}^{(2)}$ is the Layer-2 basis component at output channel $k$, angular-momentum degree $l_3$, and magnetic projection $m_3$. The sum over $j$ includes only neighbors of atom $i$ that belong to a different monomer and lie within the intermolecular cutoff $r_{\max}^{\mathrm{inter}}$. The Clebsch--Gordan coefficient $C_{l_1m_1,l_2m_2}^{l_3m_3}$ couples the edge angular indices $l_1,m_1$ with the source-feature angular indices $l_2,m_2$ to produce the output angular indices $l_3,m_3$. The spherical harmonic \(Y_{l_1m_1}(\bm{u}_{ij})\) depends on the direction from atom $i$ to atom $j$. The Layer-1 node feature $h_j^{(1)}$ collects the feature channels and angular components associated with atom $j$; in Eq.~\ref{eq:layer2_convolution}, $h_{j,\widetilde{k}l_2m_2}^{(1)}$ denotes its component in source channel $\widetilde{k}$, angular-momentum degree $l_2$, and magnetic projection $m_2$. The learnable weights $W_{k\widetilde{k}l_2}^{(2)}$ mix the source channels $\widetilde{k}$ into output channel $k$ at angular-momentum degree $l_2$.

The raw BAEB radial basis functions are $S_{ij,n}(r_{ij})$, where $n=1,\ldots,N_{\mathrm r}$ and $N_{\mathrm r}$ is the total number of radial channels. These basis functions form the input vector $\bm{S}_{ij}^{\mathrm{BAEB}}= \bigl(S_{ij,1}(r_{ij}),\ldots,S_{ij,N_{\mathrm r}}(r_{ij})\bigr)$ to the radial MLP. The MLP generates the learned radial weight $R_{kl_1l_2l_3}^{\mathrm{BAEB}}(r_{ij})$, indexed by output channel $k$ and angular-momentum degrees $l_1$, $l_2$, and $l_3$.

Because the full node-feature tensor $h_j^{(1)}$ has already been updated through intramonomer message passing, it encodes the intramolecular environment of atom $j$. Each cross-monomer contribution is therefore conditioned on this environment-resolved feature. For the energy term $K$, $B_i^{(2),K}$ denotes the full symmetrized product-basis tensor used by that component's readout; it is constructed from the shared Layer-2 basis tensor $A_i^{(2)}$ using Eq.~\ref{eq:tensor_product}. 

The learned short-range intermolecular contribution is truncated beyond $r_{\max}^{\mathrm{inter}}$. If atom $i$ has no neighbors $j\in\mathcal N(i)$ from other monomers within this cutoff, its Layer-2 neighbor sum is empty and its learned intermolecular contribution is zero.

We use the following shared intermolecular radial basis for all learned energy components, built on the B{\"o}hm--Ahlrichs description of short-range repulsion~\cite{bohm1982study}:
\begin{equation}
S_{ij,n}(r_{ij})
=
\alpha_n C_{ij}
\exp\!\left(-\beta_n\eta_{ij}r_{ij}\right)
f_{\mathrm{cut}}(r_{ij}),
\qquad
n\in\{1,\ldots,N_{\mathrm r}\}.
\label{eq:shared_baeb_basis}
\end{equation}
\noindent
where \(i\) and \(j\) index atoms in different monomers, and \(r_{ij}\) is their interatomic distance. The index \(n\) selects one of the \(N_{\mathrm r}\) radial basis functions, and \(S_{ij,n}(r_{ij})\) is its value for atom pair \(i,j\). The learnable parameters \(\alpha_n\) and \(\beta_n\), shared across energy components, scale the basis amplitude and decay, respectively. \(C_{ij}\) and \(\eta_{ij}\) are the pair-specific prefactor and decay parameter, formed from the element-specific parameters \(\widetilde C_i\) and \(\widetilde{\eta}_i\). These element-specific parameters are initialized from atomic orbital energies and optimized during training. The function \(f_{\mathrm{cut}}\) is a smooth cutoff envelope that vanishes at and beyond the intermolecular cutoff \(r_{\max}^{\mathrm{inter}}\). More details are provided in Section S3 of the Supporting Information.

The short-range exponential profile is motivated by the electrostatic correction and exchange repulsion. Its learnable set of exponential radial basis functions also provides flexibility for representing polarization and correlation over the finite interaction range. Inverse-power functions admit an exponential integral representation and can be approximated by finite sums of exponentials on a bounded interval~\cite{beylkin2010exponential}. 

For electrostatics, the multipole expansion truncated at the quadrupole level recovers the long-range part of the interaction but not charge penetration or density overlap at short range (Section~S2 of the Supporting Information). The network therefore supplies only this short-range correction, and the predicted electrostatic component is:
\begin{equation}
\widetilde{\Delta E}^{\mathrm{ele}}
=
\Delta E_{\mathrm{MTP}}
+
\widetilde{\Delta E}^{\mathrm{ele,res}},
\label{eq:total_electrostatic_energy}
\end{equation}
where $\Delta E_{\mathrm{MTP}}$ is the multipolar baseline evaluated with the MBIS moments of the  monomers, and $\Delta E^{\mathrm{ele,res}}$ is the reference short-range residual; $\widetilde{\Delta E}^{\mathrm{ele,res}}$ denotes its model prediction. Throughout this work, a tilde denotes a predicted quantity, and the same symbol without a tilde denotes the corresponding reference value.

For the correlation term, the reference decomposition is evaluated at the B3LYP-D3(BJ)/def2-TZVP level, so the reference $\Delta E^{\mathrm{corr}}$ already contains the dispersion contribution. The network learns the dispersion-free residual:
\begin{equation}
\begin{aligned}
\Delta E^{\mathrm{corr,res}}
&\equiv \Delta E^{\mathrm{corr}}
-\Delta E_{\mathrm{D3(BJ)}}^{\mathrm{disp}}\\
&=\Delta E_{\mathrm{C}}[\rho]
+(1-\lambda)\bigl(
\Delta E_{\mathrm{X}}[\rho]
-\Delta E_{\mathrm{ex}}^{\mathrm{HF}}
\bigr),
\end{aligned}
\label{eq:correlation_residual}
\end{equation}
where $\Delta E_{\mathrm{D3(BJ)}}^{\mathrm{disp}}$ is the D3(BJ) dispersion energy of the same dimer\cite{D3_1,D3_2,D3_3}, $\Delta E_{\mathrm{C}}[\rho]$ is the correlation functional evaluated with the density $\rho$ of the superimposed monomers, and $\Delta E_{\mathrm{X}}[\rho]$ is the semilocal exchange functional evaluated with the same density. The term $\Delta E_{\mathrm{ex}}^{\mathrm{HF}}$ is the Hartree--Fock exchange energy evaluated with the one-particle density matrix of the superimposed monomers, and $\lambda$ is the fraction of exact exchange in the exchange--correlation functional ($\lambda=0.2$ for B3LYP), so that $(1-\lambda)$ scales the difference between the semilocal and the exact exchange. The network output $\widetilde{\Delta E}^{\mathrm{corr,res}}$ is trained to reproduce this residual, and the predicted correlation component follows from restoring the analytic dispersion term:
\begin{equation}
\widetilde{\Delta E}^{\mathrm{corr}}
=
\widetilde{\Delta E}^{\mathrm{corr,res}}
+
\Delta E_{\mathrm{D3(BJ)}}^{\mathrm{disp}},
\label{eq:correlation_energy}
\end{equation}
so that the dispersion is counted exactly once.

\subsection{Dual-Channel Energy Readout}
\label{subsec:dual_channel_readout}

After message passing, TOD-MACE extracts the rotationally invariant scalar node features ($L=M=0$) from Layer-1 and Layer-2. These multi-scale features are then independently mapped to target intra-monomer environmental corrections ($\widetilde{\Delta E}_{i}^{\mathrm{env},K}$) and effective intermolecular energies ($\widetilde{\Delta E}_{i}^{\mathrm{eff\text{-}inter},K}$) via a dual-channel readout.

The layer-specific energy contributions for a target physical term $K$ are defined as:
\begin{equation}
\widetilde{\Delta E}_{i}^{\mathrm{env},K}
=
\begin{cases}
\displaystyle
\sum_{k} W_{\mathrm{intra},k}^{K} h_{i,k00}^{(1)},
&
\text{if } N_{\mathcal{M}(i)}>1,
\\[1.5ex]
0,
&
\text{if } N_{\mathcal{M}(i)}=1.
\end{cases}
\label{eq:intra_readout}
\end{equation}

\begin{equation}
\widetilde{\Delta E}_{i}^{\mathrm{eff\text{-}inter},K}
=
\operatorname{MLP}_{\mathrm{inter}}^{K}
\left(
\left\{h_{i,k00}^{(2),K}\right\}_{k}
\right)
\label{eq:inter_readout}
\end{equation}

\noindent where $W_{\mathrm{intra},k}^{K}$ denotes the component-specific linear readout weights, and $\operatorname{MLP}_{\mathrm{inter}}^{K}$ is a component-specific nonlinear map from the Layer-2 channels $\{h_{i,k00}^{(2),K}\}_k$ to the atomic effective intermolecular contribution. Both displayed energies are per-atom contributions to component $K$.

This heterogeneous readout reflects underlying chemical physics. Layer-1 captures bounded, localized covalent deformations and baseline electronic shifts upon complexation, which are efficiently modeled via a linear transformation to suppress overfitting. Conversely, Layer-2 targets complex, non-pairwise additive quantum responses.

\subsection{Data Set and Training}

\subsubsection{Atomic Property Module}
\label{subsec:atomic_property_training}

We adopted the monomer dataset curated by Glick et al.\cite{glick2021,glick2024apnet}, which comprises 53,173 molecular conformations (46,623 primarily neutral, drug-like monomers and 6,550 charged species from the Splinter dataset~\cite{splinter}). The elemental composition covers H, C, N, O, F, Na, P, S, Cl, and Br. To place all reference quantities on the same electronic-structure footing, we recomputed the monomer orbitals and densities for every conformation in this work at the HF/cc-pVDZ and B3LYP/def2-TZVP levels. Atomic multipoles (charges, dipoles, and quadrupoles) were subsequently extracted via the MBIS partitioning scheme implemented in Psi4~\cite{Psi4}. At each level of theory, the dataset was randomly partitioned into training, validation, and test sets at an 8:1:1 ratio.

At each reference level, the atomic-property model was trained to reproduce the MBIS atomic charges, dipoles, and traceless quadrupoles using an equally weighted mean-squared-error objective. The resulting atomic-property predictions were held fixed during subsequent interaction-energy training. Details of the training objective, model architecture, and optimization settings are provided in Section~S4.1 of the Supporting Information.

\subsubsection{Interaction Energy Module}
\label{subsec:interaction_energy_training}

The interaction-energy datasets comprise over 83,000 geometries from the dimer-scan subset of DES370K~\cite{donchev2021des}, including approximately 26,000 charged systems, alongside approximately 1.7 million dimers from the Splinter dataset~\cite{splinter,glick2024apnet}.

The DM-EDA terms of the DES370K datasets were calculated at the B3LYP-D3(BJ)/def2-TZVP level using a development version of XEDA,\cite{XEDA} with counterpoise corrections applied for basis set superposition error (BSSE).\cite{Boys1970BSSE} For the Splinter dataset, the SAPT0 components were calculated at the HF/aug-cc-pV(D+d)Z level.\cite{splinter} For the corresponding $\Delta E_{\mathrm{MTP}}$ corrections, level-specific atomic property models predict MBIS atomic multipoles from references computed at B3LYP/def2-TZVP for DM-EDA and HF/cc-pVDZ for SAPT0; the latter matches the computational level used in the AP-Net study~\cite{glick2024apnet}. The elements represented in both datasets included H, C, N, O, F, Na, P, S, Cl, and Br. Each dataset was randomly divided into training, validation, and test sets in an 8:1:1 ratio.

Each component was trained against a target derived from the reference decomposition. Electrostatics and correlation were trained against the reference residuals $\Delta E^{K,\mathrm{res}}$, whereas exchange--repulsion and polarization were fitted directly to $\Delta E^K$. The analytic terms used to define the electrostatic and correlation residuals are given in Eqs.~\ref{eq:total_electrostatic_energy} and \ref{eq:correlation_residual}. Each component-specific network was trained by minimizing its corresponding Huber loss $\mathcal{L}_K$:
\begin{equation}
\begin{gathered}
\mathcal{L}_{K}
=
\frac{1}{N_{\mathrm{b}}}
\sum_{n=1}^{N_{\mathrm{b}}}
\ell_{\delta}(\varepsilon_n^K),
\\[1ex]
\varepsilon_n^K
=
\begin{cases}
\widetilde{\Delta E}_{n}^{K,\mathrm{res}}
-
\Delta E_{n}^{K,\mathrm{res}},
& K\in\{\mathrm{ele},\mathrm{corr}\}, \\[0.8ex]
\widetilde{\Delta E}_{n}^{K}
-
\Delta E_{n}^{K},
& K\in\{\mathrm{exrep},\mathrm{pol}\}.
\end{cases}
\end{gathered}
\label{eq:interaction_huber_loss}
\end{equation}
where $N_{\mathrm{b}}$ is the mini-batch size, $n$ indexes a training example in the mini-batch, and $\varepsilon_n^K$ is the scalar prediction error for component $K$. A tilde denotes a network prediction. The Huber loss for this error is:
\begin{equation}
\ell_{\delta}(\varepsilon_n^K)
=
\begin{cases}
\dfrac{1}{2}(\varepsilon_n^K)^2,
& |\varepsilon_n^K|\leq\delta, \\[1ex]
\delta\left(|\varepsilon_n^K|-\dfrac{1}{2}\delta\right),
& |\varepsilon_n^K|>\delta.
\end{cases}
\label{eq:huber_loss_function}
\end{equation}
It penalizes errors quadratically for $|\varepsilon_n^K|\leq\delta$ and linearly for $|\varepsilon_n^K|>\delta$. We set the transition parameter to $\delta=2.0\,\mathrm{kcal\,mol^{-1}}$. The component-specific reference and predicted quantities follow Table~\ref{tab:notation}.

At inference, the analytic terms are added back to the corresponding network outputs (Eqs.~\ref{eq:total_electrostatic_energy} and \ref{eq:correlation_energy}), so that the D3(BJ) dispersion is counted exactly once. The total interaction energy is obtained by summing the four predicted components. No separate model is trained for $\Delta E^{\mathrm{int}}$; therefore, the total error reported in Table~\ref{tab:des370k_combined} reflects partial cancellation of the component errors.

TOD-MACE uses two topology-decoupled layers with 128 hidden channels and $L_{\max}=1$. Layer-1, which encodes each monomer's local intramolecular environment, and Layer-2, which uses environment-resolved features, have cutoff radii of $5.0~\text{\AA}$ and $8.0~\text{\AA}$, respectively. Further details on the model settings and optimization are given in Section~S4.2 of the Supporting Information.

\section{Results and Discussion}

\subsection{Performance of TOD-MACE on the DES370K subset dataset}

\begin{figure*}[htbp]
    \centering
    \includegraphics[width=1.00\textwidth]
    {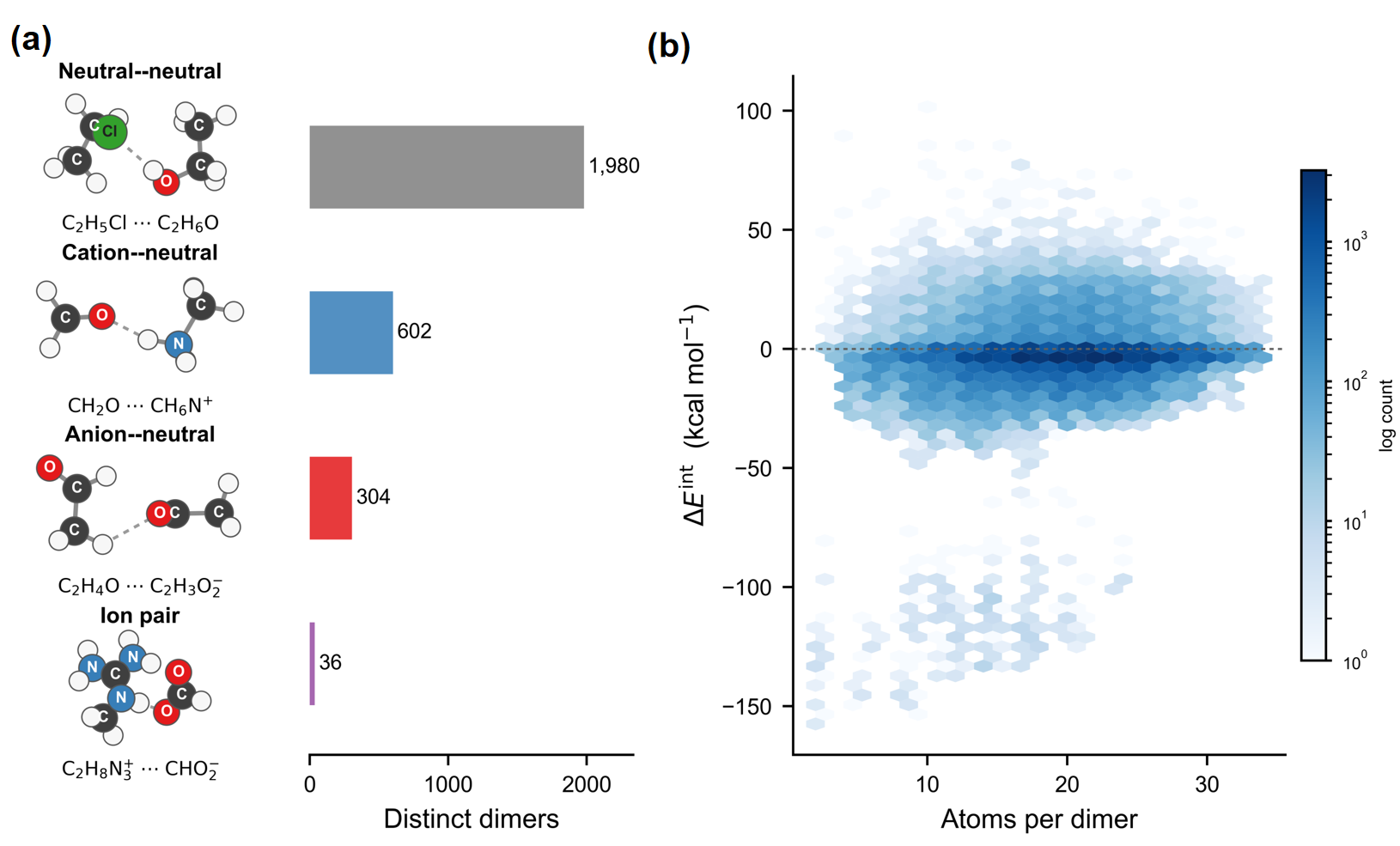}
    \caption{Chemical and energetic coverage of the selected
    QM-optimized DES370K subset~\cite{donchev2021des}.
    (a) Representative complexes and the numbers of distinct dimer types are shown for neutral--neutral, cation--neutral, anion--neutral, and ion-pair interactions.
    (b) The distribution of total interaction energies, calculated using the DM-EDA method at the B3LYP-D3(BJ)/def2-TZVP level, as a function of the number of atoms per dimer.}
    \label{fig:des370k_subset}
\end{figure*}

The DES370K subset comprises about 83,000 dimers (2 to 34 atoms per dimer), spanning 2,922 distinct dimer types: 1,980 neutral-neutral, 602 cation-neutral, 304 anion-neutral, and 36 ion pairs~\cite{donchev2021des}. With total interaction energies predominantly between \(-50\) and \(50~\mathrm{kcal\,mol^{-1}}\), this subset offers diverse intermolecular chemical environments well suited for studying non-covalent interactions and benchmarking the TOD-MACE model in Figure~\ref{fig:des370k_subset}.

\begin{table*}[htbp]
\centering
\captionsetup{justification=raggedright,singlelinecheck=false}
\caption{Performance on the DES370K test set
($\mathrm{kcal\,mol^{-1}}$)}
\label{tab:des370k_combined}
\footnotesize
\renewcommand{\arraystretch}{1.15}
\setlength{\tabcolsep}{2.8pt}

\resizebox{\textwidth}{!}{%
\begin{tabular}{@{}llcccccccccc@{}}
\toprule
& & \multicolumn{2}{c}{MACE}
  & \multicolumn{2}{c}{MACE (Layer-1+Bessel)}
  & \multicolumn{2}{c}{MACE (BAEB)}
  & \multicolumn{2}{c}{TOD-MACE (Bessel)}
  & \multicolumn{2}{c}{TOD-MACE (BAEB)} \\
\cmidrule(lr){3-4}
\cmidrule(lr){5-6}
\cmidrule(lr){7-8}
\cmidrule(lr){9-10}
\cmidrule(lr){11-12}
\textbf{Component}
& \textbf{Metric}
& \textbf{Mean (SD)} & \textbf{Ensemble}
& \textbf{Mean (SD)} & \textbf{Ensemble}
& \textbf{Mean (SD)} & \textbf{Ensemble}
& \textbf{Mean (SD)} & \textbf{Ensemble}
& \textbf{Mean (SD)} & \textbf{Ensemble} \\
\midrule

\multirow{2}{*}{$\Delta E^{\mathrm{ele}}$}
& RMSE
& $0.125_{(0.010)}$ & 0.102
& $0.103_{(0.011)}$ & 0.086
& $0.120_{(0.001)}$ & 0.109
& $0.079_{(0.008)}$ & 0.066
& $\boldsymbol{0.061_{(0.004)}}$ & \textbf{0.054} \\
& MAE
& $0.049_{(0.006)}$ & 0.038
& $0.042_{(0.002)}$ & 0.032
& $0.040_{(0.003)}$ & 0.034
& $0.033_{(0.002)}$ & 0.026
& $\boldsymbol{0.029_{(0.001)}}$ & \textbf{0.024} \\

\addlinespace[3pt]

\multirow{2}{*}{$\Delta E^{\mathrm{exrep}}$}
& RMSE
& $0.263_{(0.018)}$ & 0.248
& $0.195_{(0.019)}$ & 0.169
& $0.284_{(0.031)}$ & 0.263
& $0.144_{(0.004)}$ & 0.124
& $\boldsymbol{0.100_{(0.008)}}$ & \textbf{0.088} \\
& MAE
& $0.061_{(0.001)}$ & 0.048
& $0.067_{(0.000)}$ & 0.051
& $0.055_{(0.000)}$ & 0.044
& $0.059_{(0.002)}$ & 0.048
& $\boldsymbol{0.043_{(0.001)}}$ & \textbf{0.037} \\

\addlinespace[3pt]

\multirow{2}{*}{$\Delta E^{\mathrm{pol}}$}
& RMSE
& $0.160_{(0.022)}$ & 0.152
& $0.082_{(0.001)}$ & 0.074
& $0.138_{(0.001)}$ & 0.132
& $0.073_{(0.007)}$ & 0.066
& $\boldsymbol{0.063_{(0.003)}}$ & \textbf{0.058} \\
& MAE
& $0.041_{(0.006)}$ & 0.033
& $0.038_{(0.000)}$ & 0.031
& $0.034_{(0.000)}$ & 0.028
& $0.034_{(0.001)}$ & 0.030
& $\boldsymbol{0.031_{(0.001)}}$ & \textbf{0.027} \\

\addlinespace[3pt]

\multirow{2}{*}{$\Delta E^{\mathrm{corr}}$}
& RMSE
& $0.049_{(0.001)}$ & 0.046
& $0.041_{(0.001)}$ & \textbf{0.038}
& $0.059_{(0.002)}$ & 0.056
& $0.048_{(0.005)}$ & 0.046
& $\boldsymbol{0.040_{(0.000)}}$ & \textbf{0.038} \\
& MAE
& $\boldsymbol{0.013_{(0.001)}}$ & \textbf{0.011}
& $0.015_{(0.000)}$ & 0.012
& $0.016_{(0.000)}$ & 0.013
& $0.015_{(0.000)}$ & 0.013
& $0.017_{(0.000)}$ & 0.015 \\

\midrule

\multirow{2}{*}{$\Delta E^{\mathrm{int}}$}
& RMSE
& \textemdash & 0.152
& \textemdash & 0.145
& \textemdash & 0.137
& \textemdash & 0.128
& \textemdash & \textbf{0.109} \\
& MAE
& \textemdash & 0.061
& \textemdash & 0.060
& \textemdash & 0.054
& \textemdash & 0.059
& \textemdash & \textbf{0.050} \\

\bottomrule
\end{tabular}%
}

\vspace{4pt}
\parbox{0.99\textwidth}{%
\footnotesize
"Mean (SD)" reports the mean and standard deviation of the individual-model errors across three models. "Ensemble" reports the errors of the three-model ensemble. For model variants labeled Bessel or BAEB, the suffix identifies the basis used in the Layer-2 interaction stage. MACE (Layer-1+Bessel) denotes the hybrid using TOD-MACE Layer-1 in its first layer and a Bessel basis in its interaction stage.}
\end{table*}

To enable a direct comparison, all five model variants were trained on the same DES370K training set and evaluated on an identical randomly selected test set of 8,298 configurations. Table~\ref{tab:des370k_combined} shows that incorporating topological decoupling reduces the root-mean-square error (RMSE) for most energy components relative to MACE, most notably for exchange-repulsion and polarization. This trend is consistent with topological decoupling enabling the model to separate weak intermolecular contributions from stronger intramolecular effects. 

The effect of the Bessel-to-BAEB substitution depends on the message-passing topology, so the two design changes are not additive. With the MACE topology retained, replacing Bessel by BAEB raises the RMSE of three components (exchange repulsion 0.248 to 0.263, electrostatics 0.102 to 0.109, correlation 0.046 to 0.056~$\mathrm{kcal\,mol^{-1}}$) and lowers only polarization (0.152 to 0.132). With the topologically decoupled architecture, the same substitution lowers all four components, for example exchange repulsion from 0.124 to 0.088~$\mathrm{kcal\,mol^{-1}}$ ($-29\%$) and electrostatics from 0.066 to 0.054 ($-18\%$). The exponential basis therefore becomes effective only once the intermonomer channel is separated from the covalent environment. Replacing the first-layer representation alone, while retaining the Bessel basis and the MACE interaction stage, already lowers the exchange-repulsion RMSE to 0.169~$\mathrm{kcal\,mol^{-1}}$ ($-32\%$) and the polarization RMSE to 0.074 ($-51\%$), which locates the gain in the intramonomer branch of the decoupling.

Unlike the other three components, the correlation mean absolute error (MAE) does not decrease along the MACE $\to$ TOD-MACE (Bessel) $\to$ TOD-MACE (BAEB) sequence: it rises from 0.011 to 0.013 and 0.015~$\mathrm{kcal\,mol^{-1}}$. The RMSE across the five variants spans 0.038--0.056~$\mathrm{kcal\,mol^{-1}}$ with no ordering, and its minimum (0.038) is shared by MACE (Layer-1+Bessel) and TOD-MACE (BAEB). Its ensemble MAE varies between 0.011 and 0.015~$\mathrm{kcal\,mol^{-1}}$ without a clear ordering among the five variants, and it is lowest for the plain MACE baseline. This is consistent with the target defined in Eq.~\ref{eq:correlation_residual}: because the analytic D3(BJ) term is removed from the learned quantity, the network is fitted to a small residual rather than to $\Delta E^{\mathrm{corr}}$ itself, and the error of that residual is not limited by the intermonomer representation that topology decoupling and the BAEB basis are designed to improve. The correlation row is therefore reported for completeness and is not used to rank the architectures.
\begin{figure*}[htbp]
    \centering
    \includegraphics[width=1.0\textwidth]{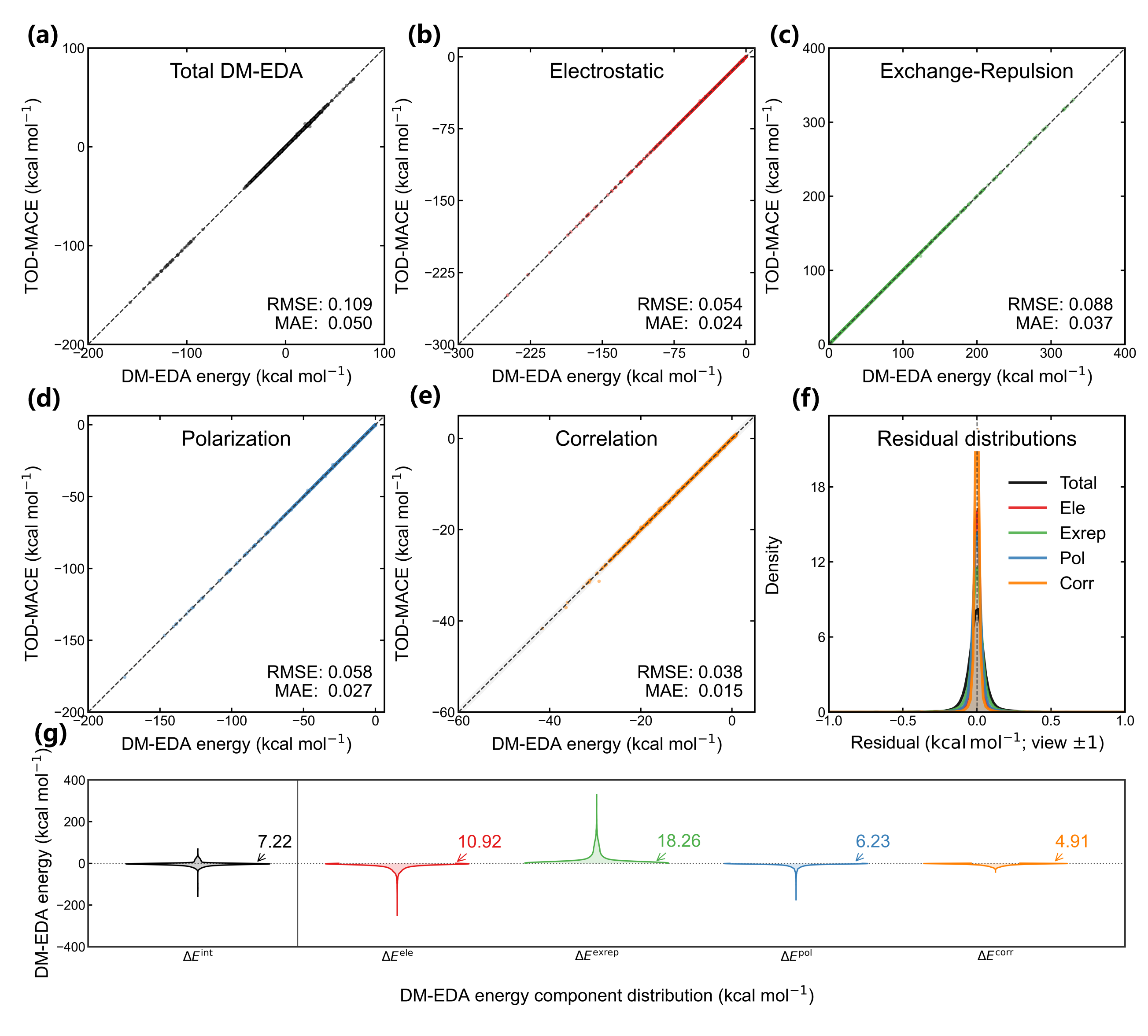}
    \caption{(a--e) Comparison of TOD-MACE (BAEB) predictions with DM-EDA reference values for the total interaction energy and its four components on the DES370K test set ($N = 8,298$). (f) Mean absolute reference energies. (g) Residual distributions within $1\,\mathrm{kcal\,mol^{-1}}$.}
    \label{fig:des370k_baeb}
\end{figure*}

The exchange-repulsion RMSE of MACE is substantially larger than its MAE (0.248 versus $0.048~\mathrm{kcal\,mol^{-1}}$), indicating that a small number of configurations contribute disproportionately to the error. This is evident among the 1,570 configurations with a minimum intermonomer distance below $2~\text{\AA}$. The exchange-repulsion and polarization RMSEs in this subset are 0.559 and $0.337~\mathrm{kcal\,mol^{-1}}$ for MACE, 0.242 and 0.129 for TOD-MACE (Bessel), and 0.183 and $0.109~\mathrm{kcal\,mol^{-1}}$ for TOD-MACE (BAEB), respectively. This comparison clearly demonstrates that topological decoupling and the BAEB basis are particularly effective for close intermolecular contacts. For TOD-MACE (BAEB), the ensemble RMSE and MAE for the total interaction energy are 0.109 and $0.050~\mathrm{kcal\,mol^{-1}}$, respectively. As shown in Figure~\ref{fig:des370k_baeb}, the model closely reproduces the reference component and total energies; the absolute total-energy error is no greater than $1~\mathrm{kcal\,mol^{-1}}$ for 8,289 of the 8,298 test configurations (99.89\%).

Such behavior corroborates the primary design principle of TOD-MACE. Topological decoupling provides a physically grounded representation that explicitly separates intra- from intermonomer neighborhoods, naturally aligning message passing with the DM-EDA interaction components. The pronounced gains for exchange-repulsion and polarization, particularly in the short-range regime, directly reflect the efficacy of this architecture.

\subsection{PEC Smoothness and Asymptotic Behavior in
Out-of-Distribution Systems}
\label{subsec:pes_smoothness_ood}

\begin{figure}[htbp]
    \centering
    \includegraphics[width=1.0\linewidth]{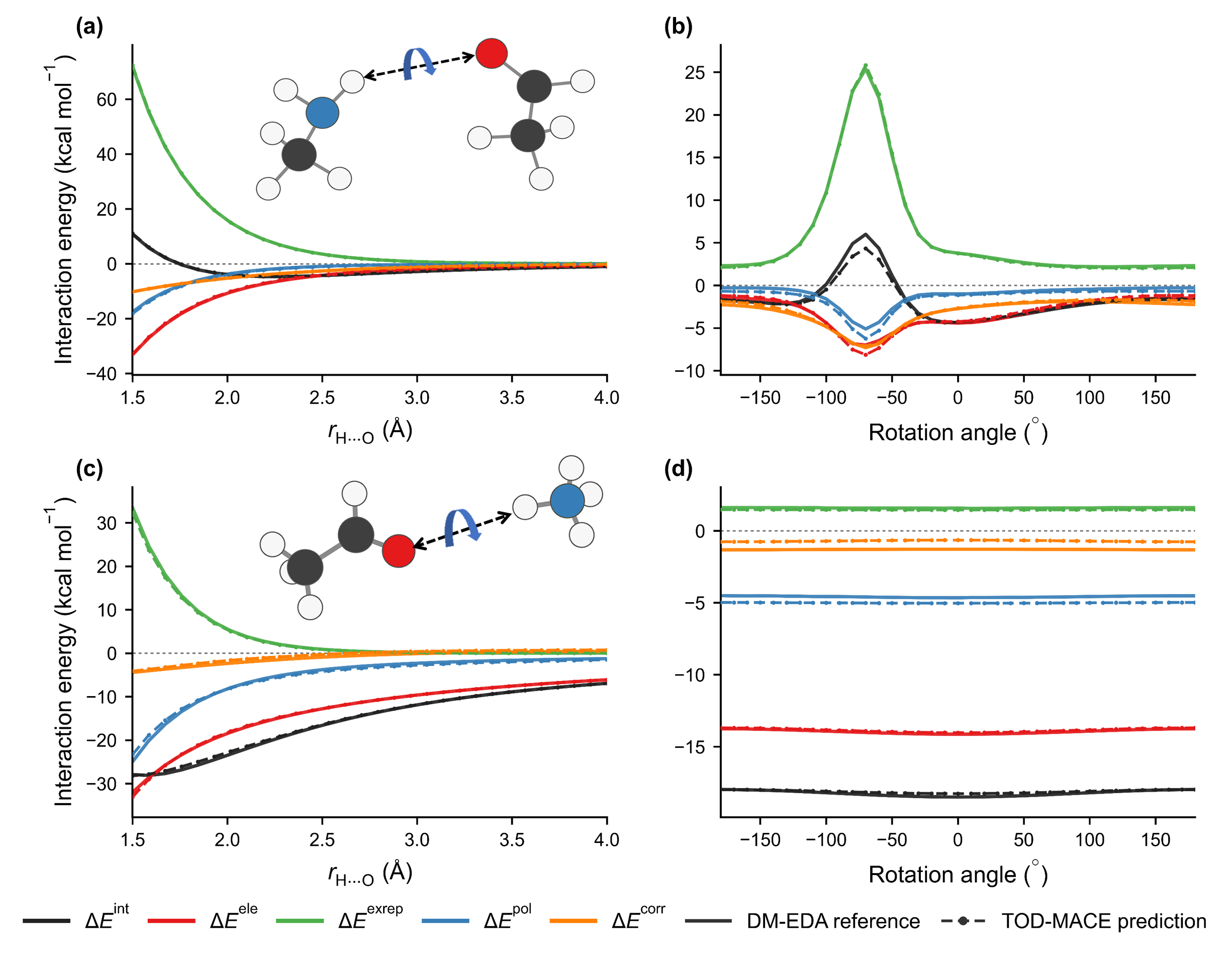}
    \caption{ DM-EDA reference and TOD-MACE potential-energy scans for two
    out-of-distribution complexes. (a) Radial dissociation and (b) rotation scans of the neutral methylamine–acetaldehyde dimer, alongside (c, d) the corresponding scans for the cationic ammonium–acetaldehyde complex. Solid and dashed curves denote the DM-EDA reference and TOD-MACE predictions, respectively.}
    \label{fig:ood_pes_scans}
\end{figure}

A robust intermolecular potential must do more than merely reproduce accurate single-point energies. It must also construct smooth and physically consistent potential-energy curves (PEC). This is critical because any artificial irregularities or spurious extrema on the PEC translate directly into erratic forces, ultimately driving unphysical molecular dynamics trajectories. To examine this behavior outside the training domain, Figure~\ref{fig:ood_pes_scans} presents the evaluation of TOD-MACE for the methylamine--acetaldehyde and ammonium--acetaldehyde complexes, neither of which appeared in the selected DES370K training subset. Specifically, radial dissociation and rigid-monomer rotation scans were performed to probe the distance and angular dependence of the total interaction energy and its individual DM-EDA components.

As demonstrated, TOD-MACE yields continuous and smooth component-resolved energy profiles along both radial and angular coordinates. Along the dissociation path, the model reproduces the steep short-range exchange repulsion alongside the gradual attenuation of attractive forces. The interaction energy of the neutral complex correctly approaches zero within the scanned range. Meanwhile, the ionic complex retains a long-range attractive tail, reflecting its slowly decaying electrostatics. Furthermore, the rotational scans reveal that TOD-MACE accurately captures the pronounced anisotropy characteristic of the neutral hydrogen-bonded complex, as well as the more muted angular variation of the ionic system.  These results indicate that TOD-MACE reproduces physically reasonable distance and orientational dependence for the two examined systems.

\subsection{Transferability to Crystallographic Protein--Fragment Interactions}
\label{subsec:bfdb_transfer}

The goal of TOD-MACE is to predict intermolecular interaction energies beyond the chemical space represented in its training data. Evaluation on a random DES370K test split alone is insufficient to establish this transferability, because the training and test sets share the same chemical space. Therefore, we examined protein-derived contacts from the BioFragment Database (BFDb)~\cite{burns2017bfdb}. BFDb was assembled from protein crystal structures and includes side-chain--side-chain and backbone--backbone fragment interactions. Our evaluation contains 3,464
BFDb-derived dimers with DM-EDA reference energies.

\begin{figure*}[!t]
    \centering
    \includegraphics[width=\textwidth]{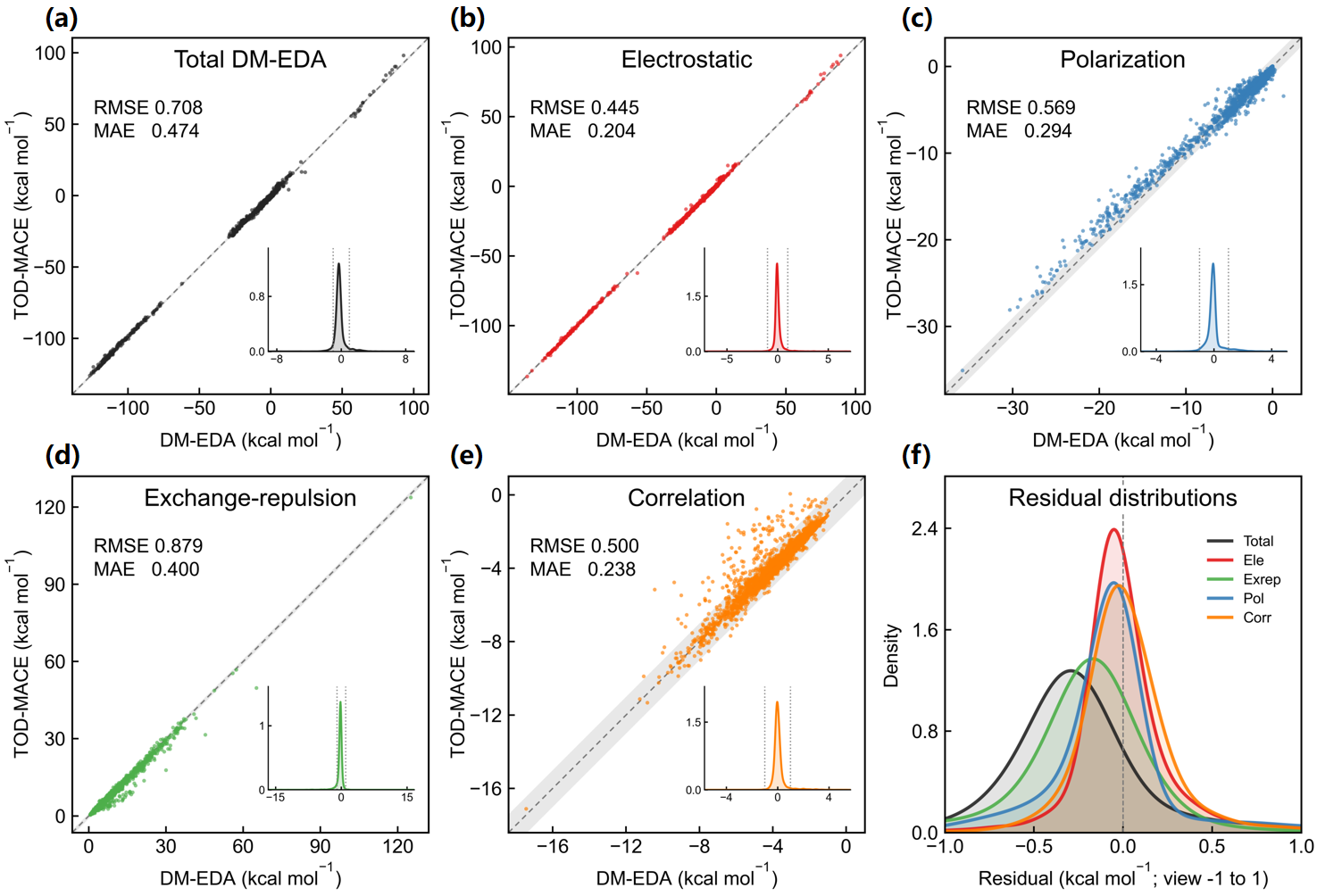}
    \caption{(a)--(e) TOD-MACE predictions of total and component-resolved interaction energies for BFDb-derived crystallographic fragment dimers. (f) Corresponding prediction-error distributions within $1\,\mathrm{kcal\,mol^{-1}}$. All energies are in $\mathrm{kcal\,mol^{-1}}$.}
    \label{fig:bfdb_predictions}
\end{figure*}

BFDb probes a different distribution of protein-derived contact geometries (12--42 atoms), with 84.0\% of dimers having minimum intermonomer distances of 2--3~$\text{\AA}$, compared with 40.1\% in the DES370K test set. As shown in Figure~\ref{fig:bfdb_predictions}, TOD-MACE nevertheless closely reproduces the DM-EDA reference energies for most BFDb dimers, achieving a total-energy MAE of 0.474 and an RMSE of 0.708~$\mathrm{kcal\,mol^{-1}}$, with 91.3\% of predictions within $1~\mathrm{kcal\,mol^{-1}}$ of the reference. Notably, BFDb includes 19 same-sign ion pairs with electrostatic energies above $+50~\mathrm{kcal\,mol^{-1}}$, a strongly repulsive regime absent from the DES370K test set examined here. Their electrostatic MAE is 1.679~$\mathrm{kcal\,mol^{-1}}$, suggesting encouraging extrapolation to strongly repulsive ionic contacts.

The larger component errors are concentrated in specific interaction environments. For exchange-repulsion, a small subset of large deviations raises the RMSE to 0.879~$\mathrm{kcal\,mol^{-1}}$, compared with an MAE of 0.400~$\mathrm{kcal\,mol^{-1}}$. All 35 dimers with the largest absolute exchange-repulsion errors are underpredicted, and 30 contain a carboxylate anion. This systematic underestimation is consistent with a shift in contact geometry, particularly toward carboxylate O···O and N···O contacts. These configurations probe different electron-density overlap patterns from the predominantly H···O nearest contacts in the DES370K carboxylate subset, challenging the transfer of the learned short-range repulsion. The remaining component errors reveal more specific challenges: exchange-repulsion is most sensitive to close-contact geometries, whereas strongly attractive polarization and correlation energies tend to be predicted with insufficient magnitude. Overall, the results extend the evaluation of TOD-MACE to protein-derived crystal contacts and indicate that adding charged and short-range configurations to training is a promising direction for improving its transferability.

\subsection{Independent Benchmark of SAPT0 Components on the Splinter Dataset}

\label{subsec:splinter_sapt0_benchmark}

To test whether the architecture is tied to a particular decomposition, we retrained TOD-MACE on SAPT0 labels and evaluated the resulting models on a held-out Splinter split. The two sets differ in zero-order orbitals (Hartree-Fock versus Kohn-Sham), one-particle basis, and energy partition, so their values are not compared term by term anywhere in this work. What the two benchmarks jointly establish is that the architecture is not tied to a particular decomposition: the same topology-decoupled design, retrained on either label set, reproduces the corresponding components with comparable accuracy.

\begin{figure*}[!t]
  \centering
  \includegraphics[
    width=1.0\textwidth,
    keepaspectratio
  ]{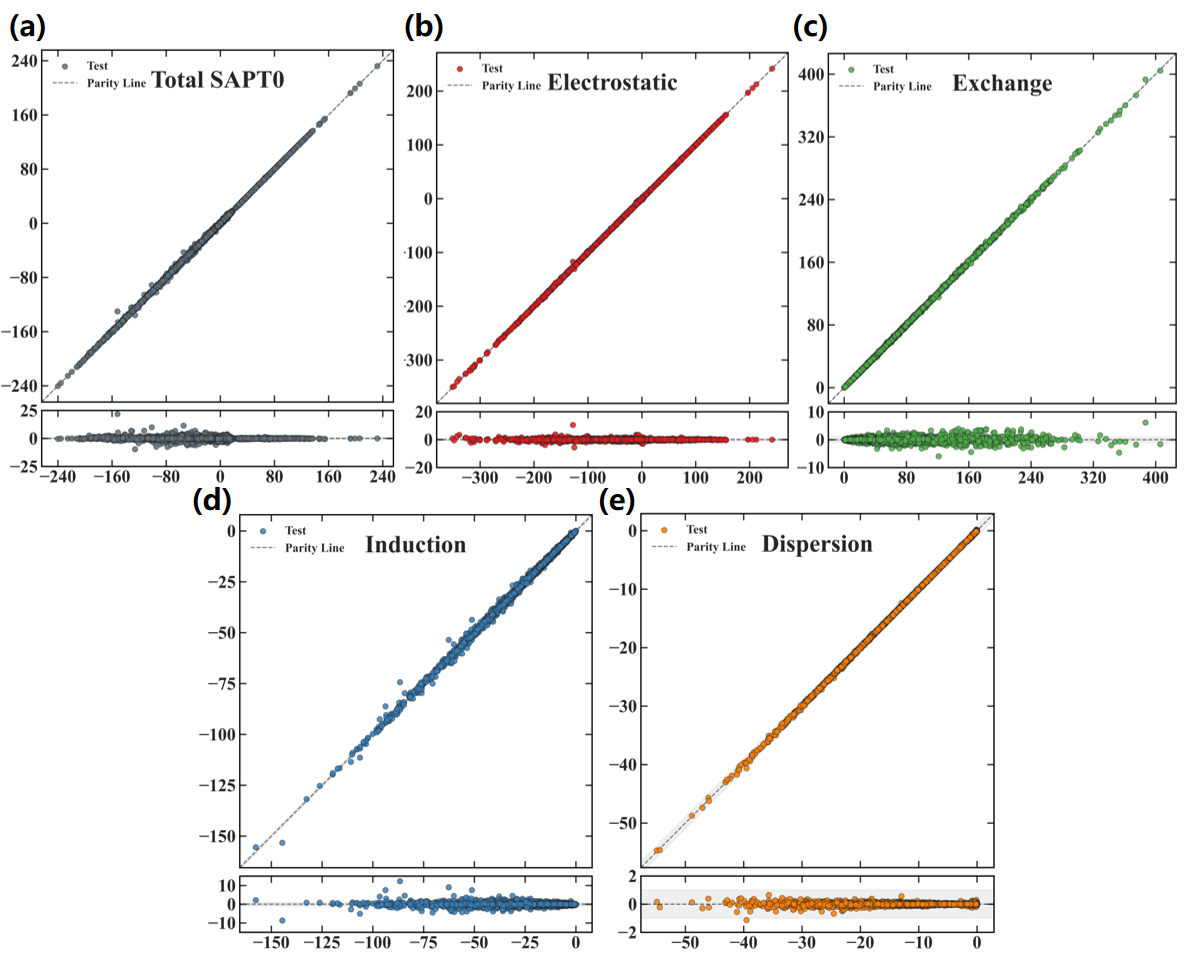}

  \caption{
 Comparison of total and component-resolved interaction energies predicted by TOD-MACE against SAPT0 reference values across 167,010 dimers from the Splinter SAPT0 test split. Residuals are shown for each panel, and all energies are given in $\mathrm{kcal\,mol^{-1}}$.
  }
  \label{fig:splinter_sapt0_predictions}
\end{figure*}

We compared TOD-MACE with our re-implementation of AP-Net~\cite{glick2024apnet}. For a controlled comparison, AP-Net was retrained using exactly the same training, validation, and test configurations as TOD-MACE, comprising 1,336,084, 167,010, and 167,010 dimers, respectively. Hardware and training configurations are detailed in Sections~S4.2 and~S4.3 of the Supporting Information. Figure~\ref{fig:splinter_sapt0_predictions} summarizes the TOD-MACE component-resolved predictions, with detailed schemes for each energy component described in Section~S5 of the Supporting Information. Table~\ref{tab:splinter_sapt0_comparison} summarizes the MAE, RMSE, and percentage of predictions within $1~\mathrm{kcal\,mol^{-1}}$ of the reference for both models. 

Each AP-Net component is an ensemble of three independently initialized models, matching the three-model TOD-MACE ensemble; the original study averaged five. On this test split the reproduction reaches a total-energy MAE of 0.219 $\mathrm{kcal\,mol^{-1}}$, close to the 0.201 $\mathrm{kcal\,mol^{-1}}$ reported by Glick et al.\cite{glick2024apnet} on their own 150K validation split, which indicates that the baseline performs as intended.

The reference interaction energies across the four components collectively span more than $500~\mathrm{kcal\,mol^{-1}}$, ranging from strongly attractive to strongly repulsive configurations. This range provides a stringent test for both TOD-MACE and AP-Net. Despite the wide energy range, TOD-MACE reproduces the reference values well. The residual distributions remain narrow. As summarized in Table~\ref{tab:splinter_sapt0_comparison}, TOD-MACE achieves lower MAEs and RMSEs than AP-Net for every SAPT0 component and the total interaction energy. Specifically, it reduces the component MAEs by $35.0\%$ to $58.7\%$, while reducing the total-energy MAE and RMSE by $45.2\%$ and $39.4\%$, respectively. The fraction of total-energy predictions with an absolute error not exceeding $1~\mathrm{kcal\,mol^{-1}}$ increases from $96.66\%$ to $99.09\%$.

\begin{table*}[!t]
  \centering
  \caption{Performance of TOD-MACE and AP-Net on the same Splinter SAPT0 test set ($N=167{,}010$) across individual energy components and the total interaction energy. All errors are reported in $\mathrm{kcal\,mol^{-1}}$.
}
  \label{tab:splinter_sapt0_comparison}

  \renewcommand{\arraystretch}{1.25}

  \begin{tabular*}{\textwidth}{@{\extracolsep{\fill}}llccc@{}}
    \toprule
    \textbf{Energy component}
    & \textbf{Model}
    & \textbf{MAE}
    & \textbf{RMSE}
    & \textbf{Acc.$^{*}$ (\%)} \\
    \midrule

    \multirow{2}{*}{Electrostatic ($\Delta E^{\mathrm{elst}}$)}
      & TOD-MACE
      & \textbf{0.077}
      & \textbf{0.138}
      & \textbf{99.87} \\
      & AP-Net
      & 0.183
      & 0.345
      & 97.88 \\
    \midrule

    \multirow{2}{*}{Exchange ($\Delta E^{\mathrm{exch}}$)}
      & TOD-MACE
      & \textbf{0.052}
      & \textbf{0.141}
      & \textbf{99.72} \\
      & AP-Net
      & 0.126
      & 0.324
      & 97.98 \\
    \midrule

    \multirow{2}{*}{Induction ($\Delta E^{\mathrm{ind}}$)}
      & TOD-MACE
      & \textbf{0.052}
      & \textbf{0.136}
      & \textbf{99.78} \\
      & AP-Net
      & 0.080
      & 0.186
      & 99.54 \\
    \midrule

    \multirow{2}{*}{Dispersion ($\Delta E^{\mathrm{disp}}$)}
      & TOD-MACE
      & \textbf{0.008}
      & \textbf{0.017}
      & \textbf{100.00} \\
      & AP-Net
      & 0.014
      & 0.028
      & \textbf{100.00} \\
    \midrule

    \multirow{2}{*}{Total ($\Delta E^{\mathrm{int}}$)}
      & TOD-MACE
      & \textbf{0.120}
      & \textbf{0.254}
      & \textbf{99.09} \\
      & AP-Net
      & 0.219
      & 0.419
      & 96.66 \\
    \bottomrule
  \end{tabular*}

  \vspace{4pt}

  \parbox{\textwidth}{%
    \footnotesize
        AP-Net denotes our re-implementation retrained on the same split (Section S4.3)\cite{glick2024apnet}. All values are averages over three independently initialized models.    $^{*}$Percentage of predictions with an absolute error not exceeding $1~\mathrm{kcal\,mol^{-1}}$.
  }
\end{table*}

The largest difference between the two models appears in exchange repulsion, the component for which their representational forms differ most: AP-Net sums atom-pair contributions, whereas TOD-MACE resolves the environment of each atom before the intermonomer message is constructed, and this difference reduces the exchange MAE and RMSE by more than 50\%. Electrostatics and dispersion require a different reading. The electrostatic prediction is the sum of an MBIS multipolar baseline and a learned residual, and the dispersion prediction is the sum of a D3(BJ) term and a learned residual (Section S5), so these two rows characterize the full prediction pipeline rather than the network alone, and the 60\% reduction in electrostatic RMSE cannot be assigned to the architecture. Separating the architectural contribution from the baseline contribution would require retraining TOD-MACE without the analytic terms, which we have not done; the ablation in Section 3.1, in which all variants share the same baselines, is the appropriate test of the architecture.

\subsection{Relative Interaction Energies}
\label{subsec:relative_interaction_energies}

\begin{figure*}[!t]
\centering
\includegraphics[
    width=1.00\textwidth,
    keepaspectratio
]{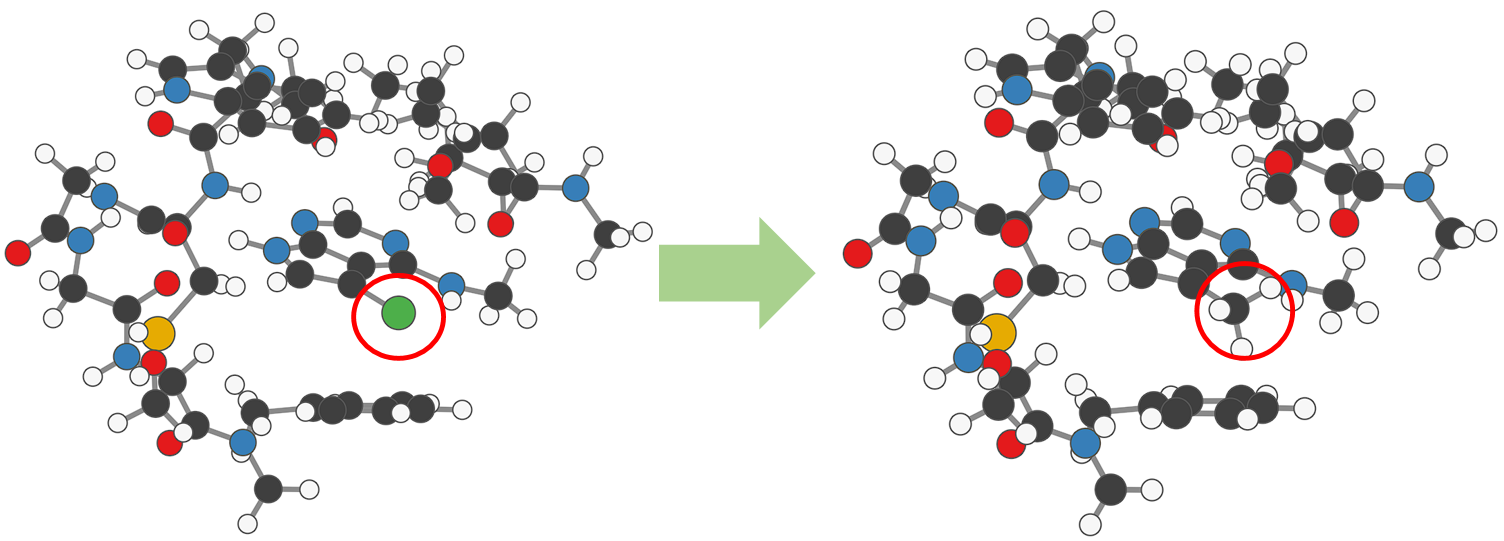}

\caption{
Representative alchemical transformation for PDB entry 4YHT. The chlorine substituent of the B-Raf-bound inhibitor (ligand 4EF) is replaced by a methyl group. The protein--ligand dimer structures were obtained from the AP-Net study~\cite{glick2024apnet}. The red circles highlight the modified substituent. The $\Delta\Delta E^{\mathrm{int}}$ value for 4YHT in Table~\ref{tab:alchemical_interaction_energy_differences} is defined as the interaction energy of the chlorine-containing complex minus
that of the methyl-substituted complex.
}
\label{fig:4yht_alchemical_substitution}
\end{figure*}

To evaluate the applicability of TOD-MACE in biomolecular systems, we examined nine matched protein--ligand dimer pairs from the AP-Net benchmark~\cite{glick2024apnet}. Each pair represents a localized chemical modification, such as substituent replacement or conformational variation, within a comparable protein-binding environment. Predicting the associated change in interaction energy can identify whether a modification strengthens or weakens the protein--ligand interaction, providing energetic guidance for substituent selection and lead optimization. As a representative example, Figure~\ref{fig:4yht_alchemical_substitution} shows the chlorine-to-methyl substitution in the 4YHT complex, for which the negative SAPT0 $\Delta\Delta E^{\mathrm{int}}$ indicates a more favorable interaction for the chlorine-containing ligand. The reported $\Delta\Delta E^{\mathrm{int}}$ values follow the ordering defined in the original AP-Net benchmark.

\begin{table*}[!t]
\centering
\captionsetup{justification=justified, singlelinecheck=false}
\caption{
Relative interaction energies, $\Delta\Delta E^{\mathrm{int}}$
($\mathrm{kcal\,mol^{-1}}$), for nine alchemical transformations.
The SAPT0 and AP-Net values are taken from the AP-Net benchmark~\cite{glick2024apnet}, whereas the TOD-MACE values were obtained from the predicted total interaction energies.
}
\label{tab:alchemical_interaction_energy_differences}

\renewcommand{\arraystretch}{1.20}
\setlength{\tabcolsep}{10pt}

\begin{tabular}{lccc}
\toprule
\textbf{PDB entry}
& \textbf{SAPT0 $\Delta\Delta E^{\mathrm{int}}$}
& \textbf{AP-Net $\Delta\Delta E^{\mathrm{int}}$}
& \textbf{TOD-MACE $\Delta\Delta E^{\mathrm{int}}$} \\
\midrule
2CJI     & $-2.07$ & $-1.67$ & $-1.96$ \\
2O7N     & $+4.16$ & $+4.26$ & $+4.28$ \\
2PR3     & $-1.03$ & $-1.42$ & $-1.59$ \\
2UZT     & $+0.17$ & $+0.91$ & $+0.06$ \\
2W26     & $-2.00$ & $-1.00$ & $-2.25$ \\
2Y5(G/H) & $-3.47$ & $-3.65$ & $-4.94$ \\
3ENS     & $-4.95$ & $-2.94$ & $-3.69$ \\
4YFF     & $+0.86$ & $+0.38$ & $+0.90$ \\
4YHT     & $-2.23$ & $-2.97$ & $-2.39$ \\
\bottomrule
\end{tabular}
\end{table*}

Across all nine matched-pair calculations (144--231 atoms), TOD-MACE successfully reproduces the sign of the SAPT0 $\Delta\Delta E^{\mathrm{int}}$ in every case. It accurately determines whether modifications like chlorine-to-methyl substitutions, cyano-to-bromine replacements, and heterocycle rotations strengthen or weaken the protein--ligand interaction. Notably, TOD-MACE yields small absolute deviations for several complexes (e.g., 0.11 and 0.04~$\mathrm{kcal\,mol^{-1}}$ for 2UZT and 4YFF, respectively). Across the nine transformations, TOD-MACE achieves a relative-energy MAE and RMSE of 0.455 and 0.684~$\mathrm{kcal\,mol^{-1}}$, respectively, compared with 0.672 and 0.866~$\mathrm{kcal\,mol^{-1}}$ for AP-Net. The largest TOD-MACE deviation occurs for 2Y5G/2Y5H, which involves a heterocycle rotation. For this pair, TOD-MACE overestimates the magnitudes of the electrostatic and induction energy differences between the two structures, accounting for most of the relative-energy error. Overall, these results demonstrate the potential of TOD-MACE for relative interaction-energy prediction in large protein–ligand complexes. It is crucial to highlight that for these nine matched protein–ligand pairs (18 dimers), employing the SAPT0/aug-cc-pV(D+d)Z approach requires approximately 18.3 days when running on 12 cores, whereas TOD-MACE accomplishes the same tasks in a mere 72 CPU-seconds (Table~S1 in the Supporting Information).

\section{Conclusions}

We developed TOD-MACE, a physics-aware equivariant framework for component-resolved prediction of non-covalent interaction energies. By topologically decoupling intramonomer and intermonomer message passing on molecular graphs, TOD-MACE combines higher-order equivariant tensor products with purpose-designed radial representations to model intermonomer coupling. This architecture is combined with charge-augmented atomic features, a multipolar electrostatic baseline, and trainable exponential radial functions for the learned energy components. Together, these features provide a flexible representation of environment-dependent, many-atom contributions to each component.

TOD-MACE reproduced total and component-resolved interaction energies on two reference sets generated by different decomposition schemes. On the selected DES370K test subset of 8,298 dimers, the three-model ensemble achieved a total-interaction-energy MAE of \(0.050~\mathrm{kcal\,mol^{-1}}\). On the Splinter SAPT0 test set, AP-Net and TOD-MACE were compared using training data drawn from the same distribution and the identical test dimers. TOD-MACE reduced the total-energy MAE from \(0.219~\mathrm{kcal\,mol^{-1}}\) for AP-Net to \(0.120~\mathrm{kcal\,mol^{-1}}\), with lower errors for all four SAPT0 components. These results support the effectiveness of topology decoupling and the associated physical representations across distinct energy-decomposition schemes.

TOD-MACE also showed promising transferability beyond the DES370K test distribution. On protein-derived fragment dimers from the BFDb evaluation set, it achieved a total-energy MAE of $0.474~\mathrm{kcal\,mol^{-1}}$. For nine matched protein--ligand transformations containing 144--231 atoms, TOD-MACE reproduced the SAPT0 direction of the interaction-energy change in every case, indicating its potential for evaluating ligand modifications in larger molecular environments. Although the present benchmarks focus on dimers, the TOD-MACE formulation is defined through monomer membership rather than being intrinsically restricted to two molecules. Its topology-decoupled construction can therefore be extended to trimers and higher-order molecular clusters, where explicit intermolecular message passing may provide a systematic framework for investigating cooperative many-body effects. 

\section*{Data Availability Statement}

The TOD-MACE source code is available at \url{https://github.com/Zhangqiang-zqzq/TOD-MACE}. The DM-EDA datasets for the DES370K and BFDb evaluations and the MBIS atomic multipole-moment datasets at two theoretical levels are available at \url{https://xacsdrive.xmu.edu.cn/f/2d134d108e474f47b561/}. The Splinter SAPT0 dataset is available from Figshare (\url{https://doi.org/10.6084/m9.figshare.22196992})~\cite{splinter}. The 18 protein--ligand dimers used for the nine matched-pair SAPT0 comparisons originate from the AP-Net study and its associated Supporting Information~\cite{glick2024apnet}.

\begin{suppinfo}
The Supporting Information contains details of the atomic-property model, the multipolar electrostatic baseline, the BAEB radial basis, model settings and optimization, and the component mappings used for the SAPT0 comparison.
\end{suppinfo}

\begin{acknowledgement}
This work was supported by the National Natural Science Foundation of China (Nos. 22473092 and 22373077) and the Fundamental Research Funds for the Central Universities (No. 20720260032).
\end{acknowledgement}

\bibliography{achemso-demo}

\begin{tocentry}
\centering
\includegraphics[width=8.25cm, height=4.45cm, keepaspectratio]{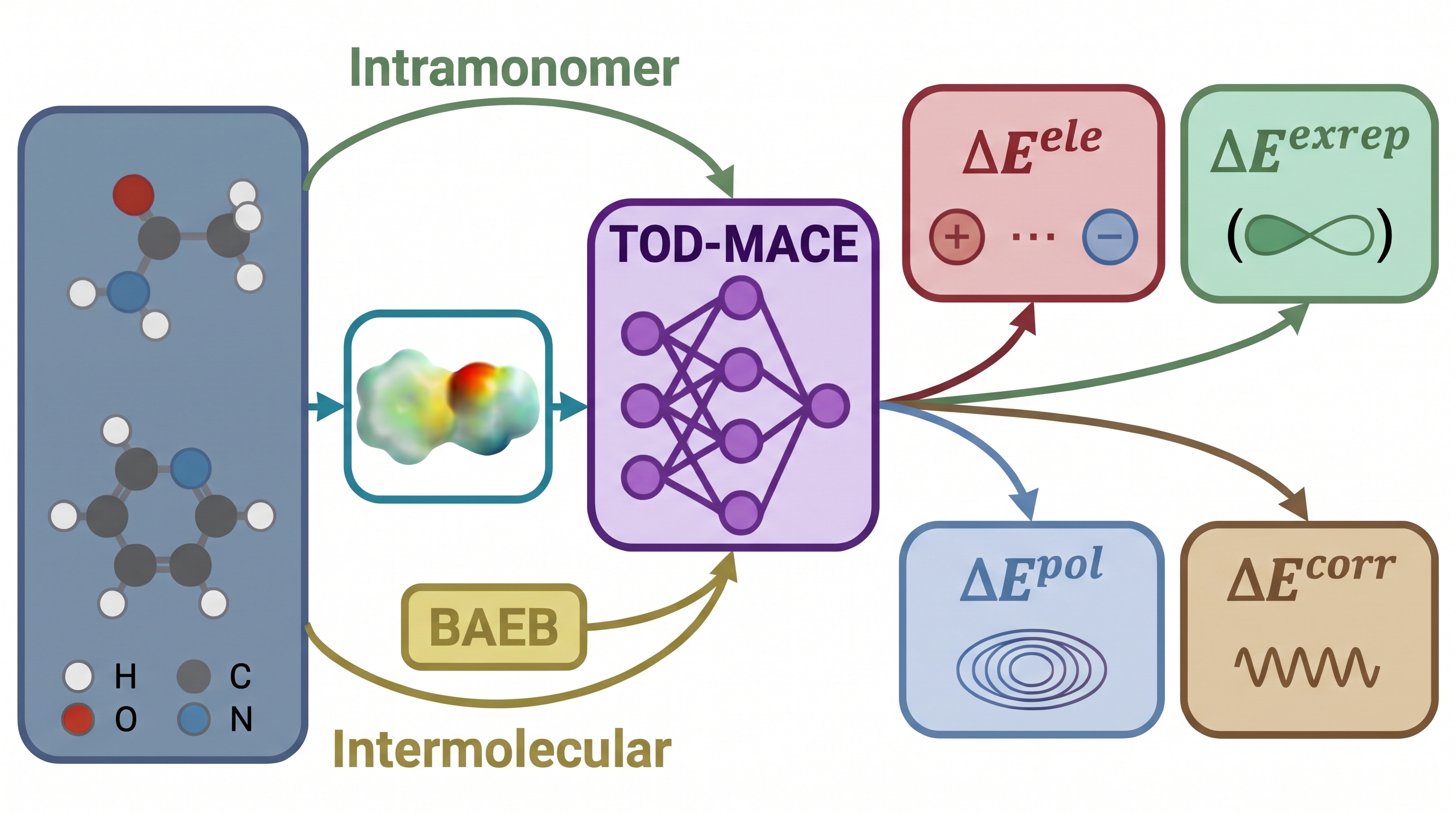}
\end{tocentry}

\end{document}



\section{Atomic Property Module}
\label{sec:si_atomic_property}

Atomic multipoles are generated during preprocessing using an
independently trained MACE atomic-property model~\cite{mace2022}. The model is
applied separately to each isolated monomer rather than to the full dimer.
Consequently, the predicted atomic properties depend exclusively on the
intramonomer geometry and elemental composition and contain no information
about the intermolecular arrangement. After preprocessing, these quantities
are stored with each configuration and held fixed during TOD-MACE optimization.

\subsection{Monomer-wise equivariant multipole prediction}
\label{subsec:si_monomer_multipoles}

For atom \(i\) in monomer \(M\), the auxiliary model constructs a final
equivariant node representation
\begin{equation}
\mathbf g_i^{(T)}
=
\operatorname{MACE}_{\mathrm{prop}}
\left(
\left\{Z_j,\mathbf r_j\right\}_{j\in\mathcal A_M}
\right),
\qquad i\in\mathcal A_M,
\label{eq:si_atomic_representation}
\end{equation}
\noindent where \(M\) labels the monomer, \(\mathcal A_M\) is its atom set, and
\(i\) and \(j\) index atoms in that set. \(Z_j\) and \(\mathbf r_j\) are the
atomic number and Cartesian position of atom \(j\), respectively. The set in
braces therefore supplies all atomic identities and positions in monomer
\(M\). The symbol \(T\) denotes the final message-passing layer,
\(\mathbf g_i^{(T)}\) is the resulting equivariant feature representation of
atom \(i\), and \(\operatorname{MACE}_{\mathrm{prop}}\) denotes the
independently trained auxiliary atomic-property model. A linear equivariant
readout \(\mathcal R_{\mathrm{prop}}\) maps this representation into the
required \(\mathrm O(3)\) irreducible
representation channels:
\begin{equation}
\left(
\widetilde q_i^{\mathrm{raw}},
\widetilde{\boldsymbol\mu}_i,
\widetilde{\boldsymbol{\mathcal Q}}_i^{(2\mathrm e)}
\right)
=
\mathcal R_{\mathrm{prop}}
\left(\mathbf g_i^{(T)}\right)
\in
1\!\times\!0\mathrm e
\oplus
1\!\times\!1\mathrm o
\oplus
1\!\times\!2\mathrm e.
\label{eq:si_multipole_readout}
\end{equation}
Following \texttt{e3nn} standard notation,\cite{e3nn} the unconstrained scalar charge $\widetilde q_i^{\mathrm{raw}}$, the three-component atomic dipole \(\widetilde{\boldsymbol\mu}_i\), and the five spherical components of the traceless atomic quadrupole     
 $\widetilde{\boldsymbol{\mathcal Q}}_i^{(2\mathrm e)}$ correspond to the $1\times0\mathrm e$, $1\times1\mathrm o$, and $1\times2\mathrm e$ irrep channels, respectively~\cite{mace2022}.

\subsection{Monomer charge conservation}
\label{subsec:si_charge_conservation}

The scalar readout is corrected analytically to reproduce the prescribed total
charge \(Q^{(M)}\) of each monomer:
\begin{equation}
\widetilde q_i
=
\widetilde q_i^{\mathrm{raw}}
+
\frac{
Q^{(M)}-
\displaystyle\sum_{j\in\mathcal A_M}\widetilde q_j^{\mathrm{raw}}
}{N_M},
\qquad i\in\mathcal A_M,
\label{eq:si_charge_conservation}
\end{equation}
where \(Q^{(M)}\) is the prescribed total charge of monomer \(M\),
\(\widetilde q_i^{\mathrm{raw}}\) is the uncorrected model charge for atom
\(i\), and \(\widetilde q_i\) is its charge after correction. The sum runs over
all atoms \(j\in\mathcal A_M\), and \(N_M=|\mathcal A_M|\) is the number of
atoms in that monomer. Because the same correction is distributed over all
atoms in the monomer,
Eq.~\ref{eq:si_charge_conservation} guarantees
\(\sum_{i\in\mathcal A_M}\widetilde q_i=Q^{(M)}\), enabling the same property model to treat
both neutral and charged monomers while preserving their prescribed total charges.

\subsection{Atomic dipole representation}
\label{subsec:si_atomic_dipole}

The 1o readout yields a three-component equivariant vector that is used directly as
the Cartesian atomic dipole,

\begin{equation}
\widetilde{\boldsymbol\mu}_i
=
\left(
\widetilde\mu_{i,x},
\widetilde\mu_{i,y},
\widetilde\mu_{i,z}
\right)^{\mathsf T}
=
\left[
\mathcal R_{\mathrm{prop}}\!\left(\mathbf g_i^{(T)}\right)
\right]_{1\mathrm o}.
\label{eq:si_atomic_dipole}
\end{equation}
where \(\widetilde{\boldsymbol\mu}_i\) is the predicted dipole vector of atom
\(i\), and \(\widetilde\mu_{i,x}\), \(\widetilde\mu_{i,y}\), and
\(\widetilde\mu_{i,z}\) are its Cartesian components along \(x\), \(y\), and
\(z\).

\subsection{Quadrupole representation and reference preprocessing}
\label{subsec:si_quadrupole_preprocessing}

The five predicted \(2\mathrm e\) components are converted to the symmetric,
traceless Cartesian quadrupole tensor \(\widetilde{\boldsymbol\Theta}_i\) by a
fixed spherical-to-Cartesian transformation:
\begin{equation}
\begin{aligned}
\widetilde{\Theta}_{i,\alpha\beta}
&=
\sum_{m=-2}^{2}
C_{\alpha\beta,m}^{(2)}
\widetilde{\mathcal Q}_{i,m}^{(2\mathrm e)},
\qquad \alpha,\beta\in\{x,y,z\},\\
\widetilde{\boldsymbol\Theta}_i
&=
\begin{pmatrix}
\widetilde{\Theta}_{i,xx} & \widetilde{\Theta}_{i,xy} & \widetilde{\Theta}_{i,xz}\\
\widetilde{\Theta}_{i,yx} & \widetilde{\Theta}_{i,yy} & \widetilde{\Theta}_{i,yz}\\
\widetilde{\Theta}_{i,zx} & \widetilde{\Theta}_{i,zy} & \widetilde{\Theta}_{i,zz}
\end{pmatrix}.
\end{aligned}
\label{eq:si_predicted_quadrupole}
\end{equation}
For atom \(i\), \(\alpha\) and \(\beta\) are Cartesian direction indices
in \(\{x,y,z\}\), and \(m=-2,\ldots,2\) indexes the five spherical
components of the even-parity \(l=2\) representation. The five components
\(\widetilde{\mathcal Q}_{i,m}^{(2\mathrm e)}\) are collected in the vector
\(\widetilde{\boldsymbol{\mathcal Q}}_i^{(2\mathrm e)}\); thus,
\(\widetilde{\mathcal Q}_{i,m}^{(2\mathrm e)}\) is its \(m\)th component.
The tensor \(C_{\alpha\beta,m}^{(2)}\) is the fixed
spherical-to-Cartesian transformation tensor. The resulting Cartesian
tensor \(\widetilde{\boldsymbol\Theta}_i\) is symmetric and traceless, as
stated in Eq.~\ref{eq:si_predicted_quadrupole_constraints}:
\begin{equation}
\widetilde{\boldsymbol\Theta}_i
=\widetilde{\boldsymbol\Theta}_i^{\mathsf T},
\qquad
\operatorname{Tr}\!\left(\widetilde{\boldsymbol\Theta}_i\right)=0.
\label{eq:si_predicted_quadrupole_constraints}
\end{equation}

The quantum-chemical reference quadrupole is initially stored
as six Cartesian components,
\begin{equation}
\boldsymbol\Theta_i^{(6)}
=
\left[
\Theta_{i,xx},\Theta_{i,xy},\Theta_{i,xz},\Theta_{i,yy},\Theta_{i,yz},\Theta_{i,zz}
\right],
\label{eq:si_reference_quadrupole_storage}
\end{equation}
where \(\boldsymbol\Theta_i^{(6)}\) is the six-entry storage vector for the
reference quadrupole of atom \(i\); its entries are the six unique Cartesian
components of a symmetric tensor, with each off-diagonal component stored
once. The six Cartesian reference components are first assembled into the symmetric
matrix \(\boldsymbol\Theta_i^{\mathrm{raw}}\):
\begin{equation}
\boldsymbol\Theta_i^{\mathrm{raw}}
=
\begin{bmatrix}
\Theta_{i,xx} & \Theta_{i,xy} & \Theta_{i,xz} \\
\Theta_{i,xy} & \Theta_{i,yy} & \Theta_{i,yz} \\
\Theta_{i,xz} & \Theta_{i,yz} & \Theta_{i,zz}
\end{bmatrix}.
\label{eq:si_reference_quadrupole_matrix}
\end{equation}
Before training, the isotropic trace is removed from the reference tensor:
\begin{equation}
\boldsymbol\Theta_i^{\mathrm{ref}}
=
\boldsymbol\Theta_i^{\mathrm{raw}}
-
\frac{1}{3}
\operatorname{Tr}\!\left(\boldsymbol\Theta_i^{\mathrm{raw}}\right)\mathbf I_3,
\label{eq:si_reference_quadrupole_projection}
\end{equation}
where \(\boldsymbol\Theta_i^{\mathrm{ref}}\)  is the traceless reference tensor used
for comparison with the prediction, \(\operatorname{Tr}\) denotes matrix
trace, and \(\mathbf I_3\) is the \(3\times3\) identity matrix. The
superscripts \(\mathrm{raw}\) and \(\mathrm{ref}\) distinguish the
unprojected matrix from the processed reference tensor. This projection
removes the isotropic component and leaves five independent degrees of freedom,
matching the dimensionality of the \(2\mathrm e\) readout in
Eq.~\ref{eq:si_multipole_readout}.

\begin{figure}[htbp]
    \centering
    \includegraphics[
        width=1.0\textwidth,
        keepaspectratio
    ]{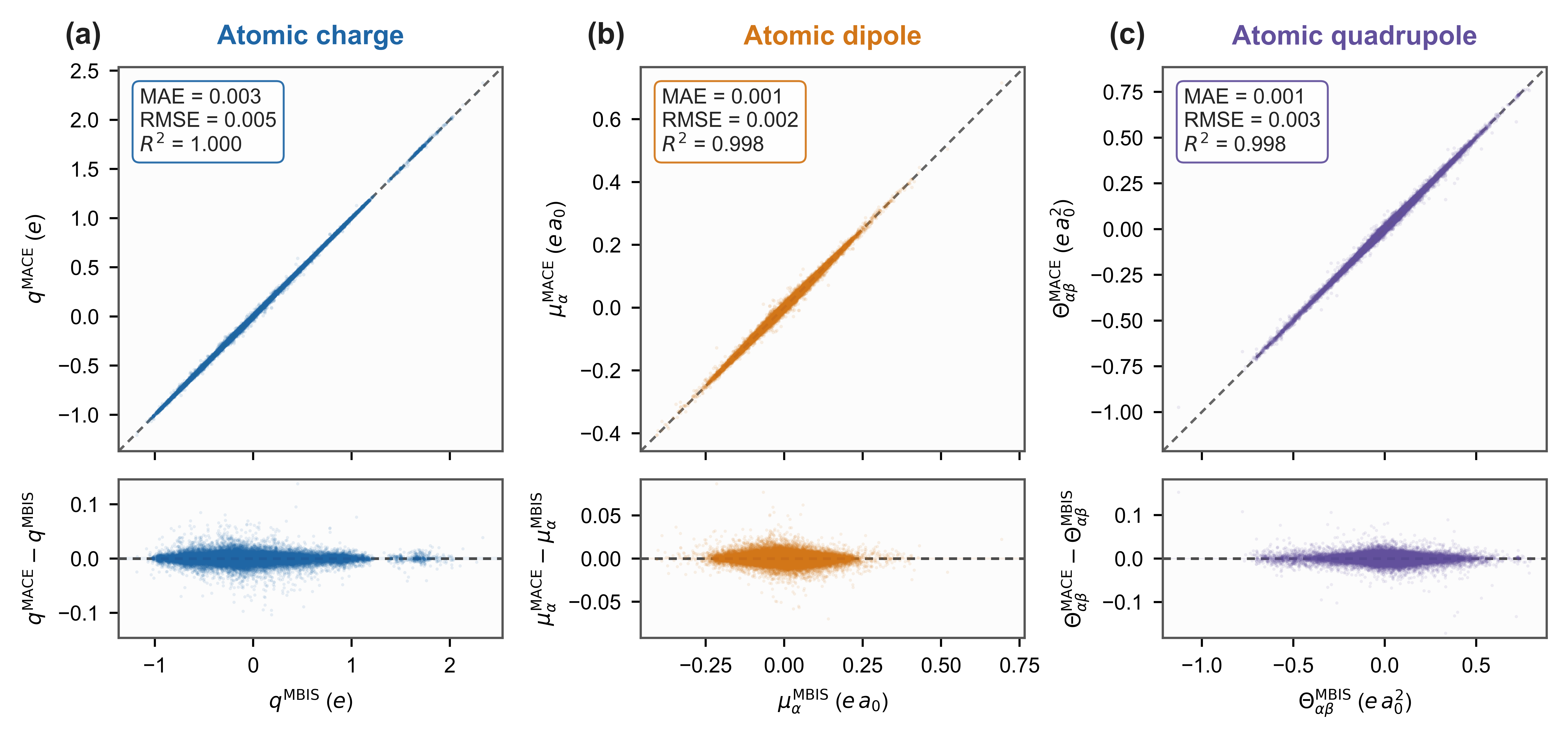}
    \caption{
    MACE predictions compared with reference MBIS
    atomic multipoles for the HF/cc-pVDZ test set comprising 5,319 molecules
    and 129,963 atoms. The upper panels compare the predicted and reference
    MBIS values, whereas the lower panels show the corresponding residuals,
    defined as MACE minus MBIS, for (a) atomic charges, (b) atomic dipole
    components, and (c) traceless atomic quadrupole components
    \(\Theta_{i,\alpha\beta}\). The plotted
    predictions are ensemble averages over three independently initialized
    models.
    }
    \label{fig:si_atomic_multipoles_hf}
\end{figure}
The ensemble MACE model accurately reproduced the MBIS atomic multipoles computed at the HF/cc-pVDZ level for a test set of 5,319 molecules, comprising a total of 129,963 atoms, as shown in Figure~\ref{fig:si_atomic_multipoles_hf}. The predicted atomic charges, dipole components, and quadrupole components achieved mean absolute errors (MAEs) of $0.003~e$, $0.001~e\,a_0$, and $0.001~e\,a_0^2$, respectively. Their corresponding root-mean-square errors (RMSEs) were $0.005~e$, $0.002~e\,a_0$, and $0.003~e\,a_0^2$.

\begin{figure}[htbp]
    \centering
    \includegraphics[width=1.0\textwidth,keepaspectratio]{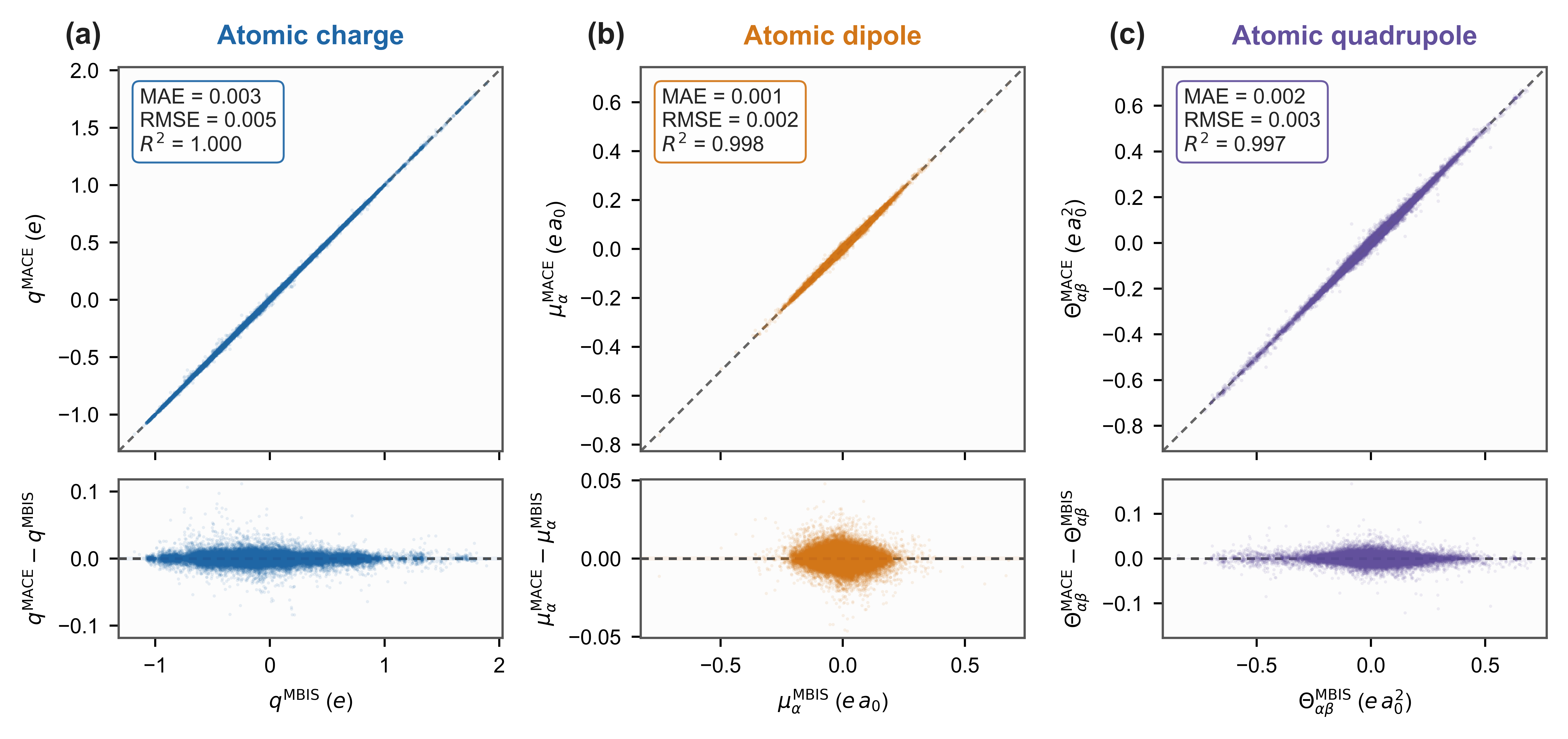}
    \caption{MACE atomic multipoles compared with
    reference MBIS multipoles for the B3LYP/def2-TZVP test set of 5,320
    molecules (122,052 atoms). The upper panels compare predictions with
    reference values; the lower panels show residuals defined as MACE minus
    MBIS for (a) atomic charges, (b) atomic dipole components, and
    (c) traceless atomic quadrupole components
    \(\Theta_{i,\alpha\beta}\). The plotted predictions are
    ensemble averages over three independently initialized models.}
    \label{fig:si_atomic_multipoles_b3lyp}
\end{figure}

The corresponding B3LYP/def2-TZVP results are shown in
Figure~\ref{fig:si_atomic_multipoles_b3lyp}. The charge, dipole-component,
and quadrupole-component MAEs are $0.003~e$, $0.001~e\,a_0$, and
$0.002~e\,a_0^2$, respectively; the corresponding RMSEs are
$0.005~e$, $0.002~e\,a_0$, and $0.003~e\,a_0^2$.

In the TOD-MACE interaction-energy model, \(\widetilde q_i\) is used in the analytical
electrostatic baseline (Section~\ref{sec:si_multipolar_baseline}) and is
concatenated with the elemental one-hot attribute to form the initial scalar
node embedding. The predicted dipole and quadrupole are also used in the
analytical multipolar baseline, but are not included in that node embedding.
This separation preserves a compact, invariant input to Layer~1 while
retaining directional electrostatic information explicitly in the physical
baseline.


\section{Multipolar Electrostatic Baseline}
\label{sec:si_multipolar_baseline}

The atomic multipoles define an explicit long-range
electrostatic contribution, relieving the learned interaction network from
having to infer the asymptotic electrostatic form solely from finite-range
training data. The baseline retains all intermolecular pair contributions from
charge--charge through quadrupole--quadrupole order.

\subsection{Interaction tensors and conventions}
\label{subsec:si_interaction_tensors}

For atoms \(i\in\mathcal A_A\) and \(j\in\mathcal A_B\) in different
monomers, define:
\begin{equation}
\mathbf R_{ij}=\mathbf r_j-\mathbf r_i,
\qquad
R_{ij}=\lVert\mathbf R_{ij}\rVert_2.
\label{eq:si_interatomic_vector}
\end{equation}
where \(\mathcal A_A\) and \(\mathcal A_B\) are the atom sets of monomers
\(A\) and \(B\); \(i\in\mathcal A_A\) and \(j\in\mathcal A_B\) index their
atoms, respectively. The vectors \(\mathbf r_i\) and \(\mathbf r_j\) are
their Cartesian positions. The vector \(\mathbf R_{ij}\)
points from atom \(i\) to atom \(j\), and \(R_{ij}\) is its Euclidean
distance, with \(\lVert\cdot\rVert_2\) denoting the Euclidean norm.
The Cartesian interaction tensors are derivatives of the Coulomb kernel:
\begin{equation}
T_{\alpha_1\cdots\alpha_n}^{(n)}(\mathbf R_{ij})
=
\kappa_{\mathrm{el}}
\frac{\partial^n}{
\partial R_{ij,\alpha_1}\cdots\partial R_{ij,\alpha_n}}
\left(\frac{1}{R_{ij}}\right),
\qquad n=0,\ldots,4,
\label{eq:si_interaction_tensors}
\end{equation}
\(T^{(n)}_{\alpha_1\cdots\alpha_n}\) is a Cartesian
interaction tensor of rank \(n\), and each \(\alpha_k\) labels one of the
Cartesian directions \(x,y,z\). The integer \(n\) is the order of the
derivative, and \(R_{ij,\alpha_k}\) is component \(\alpha_k\) of
\(\mathbf R_{ij}\). The factor \(\kappa_{\mathrm{el}}\) converts the
Coulomb kernel to the chosen charge, length, and energy units. For \(n=0\), the derivative tensor reduces to the scalar
Coulomb kernel.
For the analytical electrostatic baseline, the predicted Cartesian
quadrupole is converted to the electrostatic convention as:
\begin{equation}
\widehat{\Theta}_{i,\alpha\beta}
=
\frac{3}{2}\widetilde{\Theta}_{i,\alpha\beta},
\qquad \alpha,\beta\in\{x,y,z\},
\label{eq:si_electrostatic_quadrupole_scaling}
\end{equation}
where \(\widetilde{\Theta}_{i,\alpha\beta}\) is the directly predicted Cartesian
quadrupole, and \(\widehat{\Theta}_{i,\alpha\beta}\) denotes its rescaled
form used in the electrostatic baseline. 

\subsection{Pairwise multipole contributions}
\label{subsec:si_pairwise_multipoles}

Using
Einstein summation over repeated Cartesian indices, the six pair contributions are
\begin{align}
E_{ij}^{qq}
&=T^{(0)}\widetilde q_i\widetilde q_j,
\nonumber\\
E_{ij}^{q\mu}
&=T_{\alpha}^{(1)}
\left(
\widetilde q_i\widetilde\mu_{j\alpha}
-\widetilde q_j\widetilde\mu_{i\alpha}
\right),
\nonumber\\
E_{ij}^{q\Theta}
&=\frac{1}{3}T_{\alpha\beta}^{(2)}
\left(
\widetilde q_i\widehat{\Theta}_{j\alpha\beta}
+\widetilde q_j\widehat{\Theta}_{i\alpha\beta}
\right),
\nonumber\\
E_{ij}^{\mu\mu}
&=-T_{\alpha\beta}^{(2)}
\widetilde\mu_{i\alpha}\widetilde\mu_{j\beta},
\nonumber\\
E_{ij}^{\mu\Theta}
&=-\frac{1}{3}T_{\alpha\beta\gamma}^{(3)}
\left(
\widetilde\mu_{i\alpha}\widehat{\Theta}_{j\beta\gamma}
-\widetilde\mu_{j\alpha}\widehat{\Theta}_{i\beta\gamma}
\right),
\nonumber\\
E_{ij}^{\Theta\Theta}
&=\frac{1}{9}T_{\alpha\beta\gamma\delta}^{(4)}
\widehat{\Theta}_{i\alpha\beta}
\widehat{\Theta}_{j\gamma\delta}.
\label{eq:si_multipole_pair_terms}
\end{align}
where \(\widetilde\mu_{i\alpha}\) is a Cartesian component of the predicted
dipole, and \(\widehat{\Theta}_{i\alpha\beta}\) is a Cartesian
component of the electrostatic quadrupole defined in
Eq.~\ref{eq:si_electrostatic_quadrupole_scaling}. The indices \(i\) and
\(j\) label atoms in different monomers, while
\(\alpha,\beta,\gamma,\delta\in\{x,y,z\}\) are Cartesian indices summed
according to the Einstein convention.  

\subsection{Learning the Electrostatic Residual}
\label{subsec:si_baseline_residual}

Summing the six contributions over all atom pairs spanning the two monomers
gives the analytical multipolar electrostatic energy:
\begin{equation}
\Delta E_{\mathrm{MTP}}
=
\sum_{i\in\mathcal A_A}
\sum_{j\in\mathcal A_B}
\left(
E_{ij}^{qq}
+E_{ij}^{q\mu}
+E_{ij}^{q\Theta}
+E_{ij}^{\mu\mu}
+E_{ij}^{\mu\Theta}
+E_{ij}^{\Theta\Theta}
\right).
\label{eq:si_multipole_baseline}
\end{equation}
where \(\mathcal A_A\) and \(\mathcal A_B\) are the atom sets of monomers
\(A\) and \(B\), respectively, and the two sums include every intermolecular
atom pair \((i,j)\). The quantity \(\Delta E_{\mathrm{MTP}}\) is the total
analytical multipolar electrostatic baseline, obtained by summing the six
pairwise terms defined above.
The multipole expansion term retains its long-range distance description. However, a finite multipole expansion cannot fully describe short-range density overlap and charge penetration~\cite{glick2021}. TOD-MACE therefore learns the complementary electrostatic residual:
\begin{equation}
\Delta E^{\mathrm{ele,res}}
=
\Delta E^{\mathrm{ele}}
-\Delta E_{\mathrm{MTP}},
\label{eq:si_electrostatic_residual}
\end{equation}
where \(\Delta E^{\mathrm{ele}}\) is the reference electrostatic interaction
energy, and \(\Delta E^{\mathrm{ele,res}}\) is its residual after subtraction
of the analytical baseline.  At inference, the total
electrostatic energy is reconstructed as:
\begin{equation}
\widetilde{\Delta E}^{\mathrm{ele}}
=
\Delta E_{\mathrm{MTP}}
+\widetilde{\Delta E}^{\mathrm{ele,res}},
\label{eq:si_electrostatic_reconstruction}
\end{equation}
where \(\widetilde{\Delta E}^{\mathrm{ele}}\) is the predicted total
electrostatic interaction energy, \(\Delta E_{\mathrm{MTP}}\) is the fixed
analytical baseline, and \(\widetilde{\Delta E}^{\mathrm{ele,res}}\) is the
network-predicted short-range residual. A tilde denotes a prediction, and the
superscript \(\mathrm{ele,res}\) identifies the electrostatic residual. The
auxiliary multipoles and the resulting analytical baseline remain fixed
throughout TOD-MACE training.

\subsection{Multipolar and DM-EDA electrostatics along a dissociation coordinate}
\label{subsec:si_multipolar_dissociation}

\begin{figure}[t]
    \centering
    \includegraphics[width=0.9\linewidth]{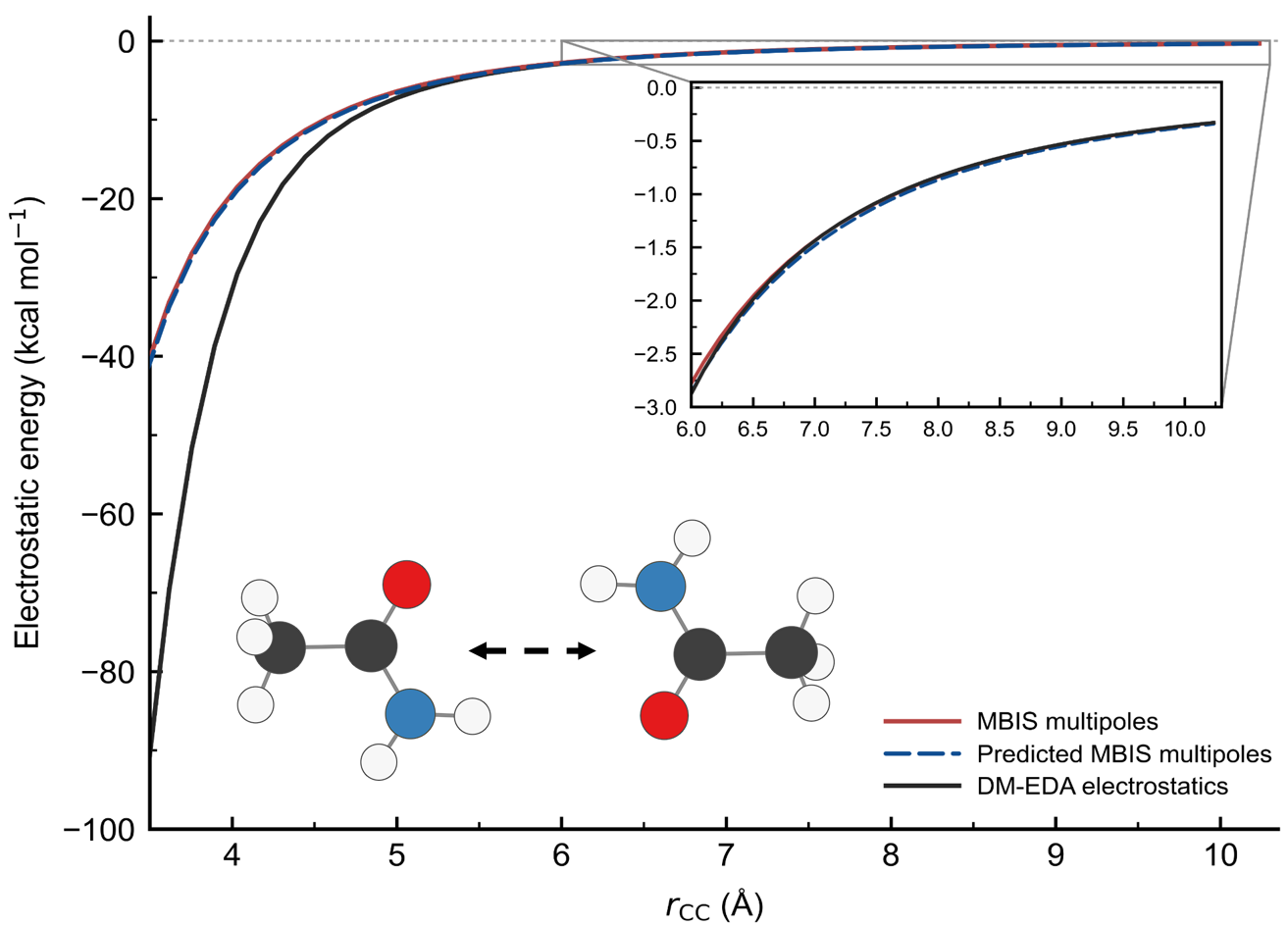}
    \caption{Electrostatic interaction energies of the
    $\mathrm{AcNH_2\cdots AcNH_2}$ dimer along the dissociation coordinate
    $r_{\mathrm{CC}}$. The solid red and dashed blue curves use reference
    MBIS and MACE-predicted multipoles, respectively; the black curve shows
    the DM-EDA electrostatic energy. The inset enlarges the long-range region.
    Energies are in $\mathrm{kcal\,mol^{-1}}$.}
    \label{fig:si_acnh2_electrostatic_dissociation}
\end{figure}

In a previous study, Glick \textit{et al.}~\cite{glick2021} evaluated the accuracy of the multipole approximation in the long-range regime by comparing electrostatic energies derived from minimal-basis iterative stockholder (MBIS) multipole expansions with symmetry-adapted perturbation theory (SAPT0) reference values. Building on this work, the present study extends the comparison to the variational density-based energy decomposition analysis (DM-EDA) method~\cite{DM-EDA}. Specifically, the DM-EDA electrostatic energies of the $\mathrm{AcNH_2\cdots AcNH_2}$ dimer were computed at the B3LYP/def2-TZVP level of theory and are shown in Figure~\ref{fig:si_acnh2_electrostatic_dissociation}. Along the dissociation coordinate, the electrostatic energies derived from MACE-predicted multipoles agree closely with those obtained from the reference MBIS multipoles. 

At the shortest intermolecular separation ($r_{\mathrm{CC}}=3.48$~\AA), the deviation between the predicted and reference multipole energies is $0.681~\mathrm{kcal\,mol^{-1}}$. However, in this short-range regime, multipole-based models yield electrostatic energies that are significantly less attractive than the DM-EDA reference. This discrepancy decreases rapidly as the separation increases. Beyond 6~\text{\AA}, both the deviation between the predicted and reference multipole energies and the deviation between the reference MBIS multipole and DM-EDA energies fall below 0.08~kcal~mol$^{-1}$. As reported previously, this pronounced short-range underestimation arises from the neglect of explicit electron-density overlap and charge-penetration effects, as well as from the inherent limitations of truncating the multipole series at the quadrupole level. Consequently, the present study uses the multipole expansion only to correct long-range electrostatic interactions. This comparison supports the use of the multipole expansion as the long-range electrostatic baseline, while motivating the learned
short-range residual in Eq.~\ref{eq:si_electrostatic_residual}.

\section{Physics-aware Radial Functions}
\label{sec:si_physics_radial}
Message passing in TOD-MACE's second interaction layer is restricted to
intermonomer edges. Each edge is expanded with a component-specific, physics-aware
Böhm--Ahlrichs exponential basis (BAEB)~\cite{bohm1982study}. For an edge from atom \(j\) to atom \(i\),
the radial module receives the distance
\(r_{ij}=\lVert\mathbf r_j-\mathbf r_i\rVert\) together with the elemental
indices of the two atoms and returns an \(N_{\mathrm r}\)-component radial feature vector.

\subsection{Orbital-energy prior and atom-pair parameters}
\label{subsec:si_orbital_pair_parameters}

The short-range branch is motivated by the exponential dependence of
closed-shell intermolecular repulsion on separation. Böhm and
Ahlrichs~\cite{bohm1982study} represented the atom--atom repulsion as:
\begin{equation}
V_{AB}(r)=C_{AB}\exp\!\left(-\eta_{AB}r\right)
\label{eq:si_bohm_repulsion}
\end{equation}
where \(V_{AB}(r)\) is the repulsive interaction for an atom pair of types
\(A\) and \(B\) at separation \(r\), \(C_{AB}\) is the pair amplitude, and
\(\eta_{AB}\) is the pair decay constant. 
Böhm and Ahlrichs further related the homonuclear parameters to the square root of the magnitude of
the highest occupied orbital energy $\varepsilon_Z$, denoted here by \(s_Z=\sqrt{\varepsilon_Z}\):
\begin{subequations}
\label{eq:si_bohm_atomic_fits}
\begin{align}
\eta_Z
&=3.573s_Z-0.8354,
\label{eq:si_bohm_eta_fit}\\
C_Z
&=443s_Z-237,
&& Z\leq 10,
\label{eq:si_bohm_c_light}\\
C_Z
&=965s_Z-491,
&& Z>10.
\label{eq:si_bohm_c_heavy}
\end{align}
\end{subequations}
where \(Z\) is the atomic number, \(s_Z\) is the square root of the
magnitude \(\varepsilon_Z\) of the highest occupied orbital energy, and
\(\eta_Z\) and \(C_Z\) are the decay constant and amplitude for a
homonuclear pair of element \(Z\). The numerical coefficients are empirical
fit parameters.
The original parameterization covers only part of the periodic table. For
supported elements whose orbital energies are not reported by Böhm and
Ahlrichs, we supplemented the missing values, where available, with the
Roothaan--Hartree--Fock atomic data of Bunge et al., which report orbital
energies for \(Z=2\)--54~\cite{Bunge1993}. These values initialize \(s_Z\) but
are not fixed during training. TOD-MACE optimizes one raw parameter
\(\theta_Z\) for each element:
\begin{subequations}
\label{eq:si_positive_atomic_parameters}
\begin{align}
\widetilde s_Z
&=\operatorname{softplus}(\theta_Z),
\qquad \theta_Z^{(0)}=s_Z,
\label{eq:si_positive_orbital_parameter}\\
\widetilde\eta_Z
&=\operatorname{softplus}
\!\left(3.573\widetilde s_Z-0.8354\right)+10^{-5},
\label{eq:si_positive_eta}\\
\widetilde C_Z
&=\operatorname{softplus}
\!\left(a_Z\widetilde s_Z+b_Z\right),
\label{eq:si_positive_c}
\end{align}
\end{subequations}
where \(\theta_Z\) is the trainable raw parameter for element \(Z\), and
\(\theta_Z^{(0)}\) is its initialization. The quantities
\(\widetilde s_Z\), \(\widetilde\eta_Z\), and \(\widetilde C_Z\) are the
effective learned orbital-energy scale, decay constant, and amplitude,
respectively. The softplus function is
\(\operatorname{softplus}(x)=\ln(1+e^x)\), which gives positive outputs. The
coefficients satisfy \((a_Z,b_Z)=(443,-237)\) for \(Z\leq10\) and
\((a_Z,b_Z)=(965,-491)\) otherwise. These transformations keep the effective
decay and amplitude parameters positive while allowing them to be refined
during training.

For a heteroatomic pair \((i,j)\), the atomic quantities are combined using
the energy-dependent hard-core rule of Böhm and Ahlrichs~\cite{bohm1982study}.
The pair weights are defined as:
\begin{equation}
p_i=\frac{1}{2\widetilde\eta_i},
\qquad
p_j=\frac{1}{2\widetilde\eta_j},
\label{eq:si_pair_rho}
\end{equation}
where \(i\) and \(j\) label the atoms in the heteroatomic pair,
\(\widetilde\eta_i\) and \(\widetilde\eta_j\) are their element-specific
effective decay constants, and \(p_i\) and \(p_j\) are the corresponding
positive combination weights. For an atom \(i\) with atomic number \(Z_i\),
\(\widetilde\eta_i=\widetilde\eta_{Z_i}\) and
\(\widetilde C_i=\widetilde C_{Z_i}\).
The pair decay constant and amplitude are then:
\begin{subequations}
\label{eq:si_pair_combination}
\begin{align}
\eta_{ij}
&=\frac{1}{p_i+p_j},
\label{eq:si_pair_eta}\\
C_{ij}
&=
\left(
\widetilde C_i^{p_i}
\widetilde C_j^{p_j}
\right)^{1/(p_i+p_j)}.
\label{eq:si_pair_c}
\end{align}
\end{subequations}
In these equations, \(\eta_{ij}\) and \(C_{ij}\) are the effective decay
constant and amplitude for pair \((i,j)\), while \(\widetilde C_i\) and
\(\widetilde C_j\) are its positive element-specific amplitudes. The
weights \(p_i\) and \(p_j\) determine how the two atomic amplitudes enter
their pair combination.
Therefore, the range and strength of short-range interactions depend on the chemical properties of the connecting intermolecular atoms. This approach makes it easier for the model to represent short-range intermolecular behavior.
\subsection{Shared short-range basis and cutoff envelope}
\label{subsec:si_shared_short_range_basis}

Each radial basis function, indexed by \(n\in\{1,\ldots,N_{\mathrm r}\}\),
has two trainable raw parameters, \(\theta_{\alpha,n}\) and
\(\theta_{\beta,n}\). Their positive
effective values are:
\begin{equation}
\alpha_n=\operatorname{softplus}(\theta_{\alpha,n}),
\qquad
\beta_n=\operatorname{softplus}(\theta_{\beta,n}),
\label{eq:si_channel_scale_decay}
\end{equation}
where \(n\in\{1,\ldots,N_{\mathrm r}\}\) indexes a radial basis function,
\(\theta_{\alpha,n}\) and \(\theta_{\beta,n}\) are its trainable raw
parameters, and \(\alpha_n\) and \(\beta_n\) are their positive effective
values. The factor \(\alpha_n\) scales the basis-function amplitude, whereas
\(\beta_n\) scales its decay rate. The softplus function is defined above.
Both raw parameter vectors were initialized with values equally spaced between 0.5 and 2.0. The BAEB basis is defined as:
\begin{equation}
S_{ij,n}(r)
=
\alpha_n C_{ij}
\exp\!\left(-\beta_n\eta_{ij}r\right).
\label{eq:si_short_range_basis}
\end{equation}
where \(S_{ij,n}(r)\) is the value of radial basis function \(n\) for atoms
\(i,j\) at separation \(r\); \(C_{ij}\) and \(\eta_{ij}\) are their pair
amplitude and decay constant, and \(\alpha_n\) and \(\beta_n\) are the
basis-function-specific amplitude and decay factors. 
The basis-function factors \(\alpha_n\) and \(\beta_n\) convert the single
physics-based pair exponential into a learnable set of radial basis functions while
retaining its element-dependent decay scale.

The trainable basis-function parameter \(\beta_n\) determines the spatial decay rate of each exponential basis function. Accordingly, the literature relations are
used here as a physics-aware initialization and atom-pair combination rule,
rather than as a frozen dimensional parametrization.

All component-specific radial basis functions are multiplied by the same compact
polynomial envelope. With \(x=r/r_{\max}^{\mathrm{inter}}\) and \(p=5\),
\begin{equation}
f_{\mathrm{cut}}(r)
=
\begin{cases}
1-21x^5+35x^6-15x^7,
& r<r_{\max}^{\mathrm{inter}},\\
0,
& r\geq r_{\max}^{\mathrm{inter}}.
\end{cases}
\label{eq:si_physical_cutoff}
\end{equation}
where \(f_{\mathrm{cut}}(r)\) is the dimensionless cutoff envelope,
\(x=r/r_{\max}^{\mathrm{inter}}\) is the distance normalized by the
intermolecular cutoff, and \(r_{\max}^{\mathrm{inter}}\) is that cutoff
radius. The cutoff parameter \(p\) is set to 5 for the polynomial envelope
shown.
The two branches give the envelope value below and at or beyond the cutoff,
respectively.
The envelope and its first two derivatives vanish at the cutoff. Accordingly,
the radial representation remains continuous through the second derivative at
\(r_{\max}^{\mathrm{inter}}\), while intermolecular edges beyond this distance
make no contribution.


\section{Training Details}
\label{sec:si_training_details}

\subsection{Atomic-property module}
\label{subsec:si_atomic_training}

Each atomic-property model was trained to reproduce the reference MBIS
charges, dipoles, and traceless quadrupoles by minimizing an equally weighted
sum of mean-squared errors~\cite{glick2024apnet}:
\begin{equation}
\mathcal{L}_{\mathrm{prop}}
=
\left\langle
\left(\widetilde q_i-q_i^{\mathrm{ref}}\right)^2
\right\rangle_i
+
\left\langle
\left(\widetilde\mu_{i\alpha}-\mu_{i\alpha}^{\mathrm{ref}}\right)^2
\right\rangle_{i\alpha}
+
\left\langle
\left(\widetilde{\Theta}_{i,\alpha\beta}
-\Theta_{i,\alpha\beta}^{\mathrm{ref}}\right)^2
\right\rangle_{i\alpha\beta}.
\label{eq:atomic_property_training_loss}
\end{equation}
where \(\mathcal{L}_{\mathrm{prop}}\) is the training loss; \(q_i\),
\(\mu_{i\alpha}\), and \(\Theta_{i,\alpha\beta}\) denote the atomic charge,
dipole component, and Cartesian quadrupole component, respectively. Tilded
quantities are model predictions, and the superscript \(\mathrm{ref}\)
denotes the corresponding MBIS reference. The quadrupole reference
\(\Theta_{i,\alpha\beta}^{\mathrm{ref}}\) is traceless. The index \(i\)
runs over atoms, while \(\alpha,\beta\in\{x,y,z\}\) index Cartesian
directions. The angle brackets denote arithmetic averages over the indices
shown beneath them, including Cartesian components where indicated.

The MACE model had two interaction layers, 32 hidden channels up to
\(L_{\max}=2\), 8 radial basis functions, and a polynomial cutoff with
parameter \(p=5\) and cutoff radius \(5.0~\text{\AA}\). Training used a batch
size of 64, AdamW with weight decay \(10^{-4}\), and an initial learning rate
of \(5\times10^{-4}\), followed by cosine annealing. An exponential moving
average (EMA) with decay 0.995 was maintained, and the checkpoint with the
lowest validation loss was selected. For each reference level, three models
with different random initializations were trained on the same data split;
their predictions were averaged at inference. All atomic-property models were
trained on a single NVIDIA GeForce RTX 5090 GPU.
\subsection{Interaction-energy module}
\label{subsec:si_interaction_training}
TOD-MACE used two topology-decoupled layers with 128 hidden channels,
\(L_{\max}=1\), and intra- and intermolecular cutoffs of 5.0 and
\(8.0~\text{\AA}\), respectively. The pretrained atomic charges were
held fixed and supplied as auxiliary node features. Both datasets used
20 radial basis functions; batch sizes were 16 for DES370K and 48 for Splinter.

Training used AdamW with weight decay \(10^{-4}\) and an initial
learning rate of \(5\times10^{-4}\), followed by linear warm-up and
cosine annealing. EMA parameters with decay 0.995 were retained from
the checkpoint with the lowest validation RMSE. For each dataset, we trained
three models with different random initializations on the same data split;
predictions from the three models were averaged at inference.
The DM-EDA models for DES370K were trained on a single NVIDIA GeForce RTX
5090 GPU. Training the Splinter SAPT0 models used three NVIDIA GeForce RTX
4090 GPUs.

\subsection{AP-Net models for SAPT0 components}
\label{subsec:si_apnet_parameters}
Four component-specific AP-Net ensembles were trained independently for the ELST, EXCH, IND, and DISP components of the Splinter SAPT0 dataset. Each ensemble member was optimized for the mean-squared error (MSE) of its target component, and the checkpoint with the lowest validation MSE was selected. The training and validation sets contained 1,336,084 and 167,010 dimers, respectively. Training was performed on a single NVIDIA GeForce RTX 5090 GPU using Adam with a learning rate of $5\times10^{-4}$ and a batch size of 48 dimers.

Each network used three message-passing iterations, hidden-layer widths of 256, 128, and 64, an atom-embedding dimension of 8, and 8 Bessel radial basis functions. The intramolecular and intermolecular cutoffs were 5.0 and $8.0~\text{\AA}$, respectively, and the asymptotic decay exponent was 3. The pretrained AP-Net atomic-property model was kept frozen. Each ensemble contained three independently initialized members, whose predictions were averaged at inference.

\section{SAPT0 Component Prediction Scheme for TOD-MACE}
\label{sec:si_sapt0_prediction}

The SAPT0 models share the topology-decoupled architecture and
exponential intermolecular radial functions used for DM-EDA
(Section~\ref{sec:si_physics_radial}).

For electrostatics, an auxiliary MACE model predicts the MBIS atomic
multipoles of isolated monomers using reference moments computed at the
HF/cc-pVDZ level. This level of theory matches that used for the MBIS
multipoles in the previous AP-Net study~\cite{glick2024apnet}. After enforcing
each monomer's total charge (Eq.~\ref{eq:si_charge_conservation}), the
predicted moments are used to evaluate the baseline
\(\Delta E_{\mathrm{MTP}}\) (Section~\ref{sec:si_multipolar_baseline}).
TOD-MACE is trained on the SAPT0 electrostatic energy after subtraction of
this baseline, and its residual prediction is added back to the baseline:
\begin{equation}
\widetilde{\Delta E}^{\mathrm{ELST}}
=
\Delta E_{\mathrm{MTP}}
+\widetilde{\Delta E}^{\mathrm{ELST,res}},
\label{eq:si_sapt0_elst_prediction}
\end{equation}
where $\widetilde{\Delta E}^{\mathrm{ELST}}$ is the predicted SAPT0
electrostatic energy, $\Delta E_{\mathrm{MTP}}$ is the multipolar
electrostatic baseline, and
$\widetilde{\Delta E}^{\mathrm{ELST,res}}$ is the network-predicted
residual. The residual is trained against
$\Delta E^{\mathrm{ELST}}-\Delta E_{\mathrm{MTP}}$,
where $\Delta E^{\mathrm{ELST}}$ denotes the SAPT0 reference
electrostatic energy.
Exchange and induction are fitted directly to their SAPT0 reference
energies.

For dispersion, Grimme D3(BJ) provides the baseline,~\cite{D3_1,D3_2,D3_3} and
TOD-MACE predicts the residual to the SAPT0 reference:
\begin{equation}
\widetilde{\Delta E}^{\mathrm{DISP}}
=
\Delta E_{\mathrm{D3(BJ)}}^{\mathrm{disp}}
+\widetilde{\Delta E}^{\mathrm{DISP,res}},
\label{eq:si_sapt0_disp_prediction}
\end{equation}
where $\widetilde{\Delta E}^{\mathrm{DISP}}$ is the predicted SAPT0
dispersion energy, $\Delta E_{\mathrm{D3(BJ)}}^{\mathrm{disp}}$
is the D3(BJ) dispersion baseline, and
$\widetilde{\Delta E}^{\mathrm{DISP,res}}$ is the network-predicted
residual. The residual is trained against
$\Delta E^{\mathrm{DISP}}
-\Delta E_{\mathrm{D3(BJ)}}^{\mathrm{disp}}$,
where $\Delta E^{\mathrm{DISP}}$ denotes the SAPT0 reference
dispersion energy.

The total SAPT0 interaction energy is obtained by summing the predicted
electrostatic, exchange, induction, and dispersion components.

\section{Computational Efficiency}
\label{sec:si_computational_efficiency}
The efficiency test reported here corresponds to the relative interaction-energy analysis in Section 3.5 of the main text and includes nine matched protein--ligand pairs (18 dimers). SAPT0 reference times were taken from the Supporting Information of the AP-Net benchmark study~\cite{glick2024apnet}. Each calculation used 12 OpenMP threads. The AP-Net and TOD-MACE CPU benchmarks used 12 CPU threads on Intel Xeon Gold 6226R processors (2.90 GHz).

\begin{table}[htbp]
\centering
\caption{CPU time for SAPT0 reference calculations and machine-learning inference on 18 dimers. All times are reported in seconds.}
\label{tab:si_computational_efficiency}
\begin{tabular}{lcc}
\toprule
Method & Total time (s) & Mean time per dimer (s) \\
\midrule
SAPT0 (Psi4) & $1.58\times10^{6}$ & $8.77\times10^{4}$ \\
AP-Net & 266 & 15 \\
TOD-MACE & 72 & 4 \\
\bottomrule
\end{tabular}
\end{table}

The total SAPT0 CPU time for the 18 dimers was $1.58\times10^{6}$ s, whereas AP-Net and TOD-MACE required 266 and 72 s, respectively. The difference between the machine-learning runtimes may partly arise from framework-dependent model-loading and initialization overheads in TensorFlow and PyTorch.

\section{Ablation Study Settings}
\label{sec:si_ablation_settings}

The five variants compared in Table~2 of the main text, namely MACE, MACE (Layer-1+Bessel), MACE (BAEB), TOD-MACE (Bessel), and TOD-MACE (BAEB), were trained on the same DES370K training set and evaluated on the same randomly selected test set of 8,298 configurations. All variants used a cutoff of
\(5.0~\text{\AA}\) in the first interaction layer and
\(8.0~\text{\AA}\) in the second. Although the interaction layers have
different roles across the model variants, these cutoff values were held
fixed to ensure a fair comparison. For variants using BAEB, this radial basis
was applied in the second interaction layer. All other model and
optimization settings were the same as those described for the
interaction-energy module in Section~\ref{subsec:si_interaction_training}.

\bibliography{SI_cited}